\documentclass[twocolumn]{aastex701}

\newcommand{\hi}{H\,\textsc{i}}
\def\hii{H\,\textsc{ii}}

\newcommand{\kms}{$\rm{km\,s^{-1}}$}
\newcommand{\K}{\,\rm{K}}

\def\hii{H\textsc{ii}}

\usepackage{color}
\usepackage{multirow}
\usepackage{amsmath} 
\usepackage{amsmath}
\usepackage{natbib}
\usepackage{graphicx}
\usepackage{mathrsfs}
\usepackage{color}
\usepackage{booktabs}
\usepackage{lipsum}
\usepackage{epstopdf}
\usepackage{adjustbox}
\defcitealias{2025ApJS..278...13L}{Paper~I}

\begin{document}

\title{First High-Sensitivity OH Measurements toward a Pulsar (PSR~J1644$-$4559)}

\author[0000-0001-7790-5498]{Mengting Liu}
\affil{Research Center for Computational Earth and Space Science, Zhejiang Laboratory, Hangzhou 311100, China}
\email[show]{liumengting@nao.cas.cn}

\author[0000-0003-3010-7661]{Di Li}
\affil{Department of Astronomy, Tsinghua University, Beijing 100084, China}
\affil{State Key Laboratory of Radio Astronomy and Technology, National Astronomical Observatories, CAS, Beijing 100101, China}
\email[show]{dili@tsinghua.edu.cn}

\author[0000-0003-0235-3347]{J.\ R.\ Dawson}
\affiliation{School of Mathematical and Physical Sciences, Macquarie University, Sydney, NSW 2109, Australia}
\affiliation{Astrophysics and Space Technologies Research Centre, Macquarie University, Sydney, NSW 2109, Australia}
\affil{CSIRO Astronomy $\&$ Space Science, Australia Telescope National Facility, P.O. Box 76, Epping, NSW 1710, Australia}
\email{joanne.dawson@mq.edu.au}

\author[0000-0001-9096-6543]{Joel M.\ Weisberg}
\affil{Department of Physics and Astronomy, Carleton College, Northfield, MN 55057}
\email{jweisber@carleton.edu}

\author[0000-0003-4961-6511]{Michael P. Busch}
\affiliation{National Radio Astronomy Observatory, Charlottesville, Virginia, USA}
\email{mpbusch@nrao.edu}

\author[0000-0003-3351-6831]{Daniel R. Rybarczyk}
\affiliation{Department of Astronomy, University of Wisconsin–Madison, 475 N. Charter St., Madison, WI 53703, USA}
\email{rybarczyk@astro.wisc.edu}

\author[0000-0003-1502-100X]{George Hobbs}
\affil{CSIRO Astronomy $\&$ Space Science, Australia Telescope National Facility, P.O. Box 76, Epping, NSW 1710, Australia}
\email{george.hobbs@csiro.au}

\author[0000-0003-4811-2581]{Donghui Quan}
\affil{Department of Physics Xi’an Jiaotong-Liverpool University 111 Ren’ai Road Suzhou 215123
P. R. China}
\affil{Research Center for Computational Earth and Space Science, Zhejiang Laboratory, Hangzhou 311100, China}
\email{donghui.quan@XJTLU.edu.cn}

\author[0000-0002-9390-9672]{Chao-Wei Tsai}
\affil{State Key Laboratory of Radio Astronomy and Technology, National Astronomical Observatories, CAS, Beijing 100101, China}
\affil{Institute for Frontiers in Astronomy and Astrophysics, Beijing Normal University,  Beijing 102206, China}
\email{cwtsai@nao.cas.cn}

\author[0000-0003-2733-4580]{Thomas Bisbas}
\affil{Research Center for Computational Earth and Space Science, Zhejiang Laboratory, Hangzhou 311100, China}
\email{tbisbas@zhejianglab.org}

\begin{abstract}

We present the first high-sensitivity, high-velocity-resolution observations of the 1665 and 1667 MHz OH main lines toward a pulsar, PSR~J1644$-$4559, using Murriyang, CSIRO's Parkes Radio Telescope.
Pulsar phase-resolved spectroscopy simultaneously provides pencil-beam optical-depth spectra ($\sigma_\tau \sim 4\times10^{-3}$) and deep beam-averaged pulsar-off spectra ($\sigma_\mathrm{T_{b}} \sim 3$ mK).
We decompose the optical-depth spectra into 13 components, resolving two known features into seven narrow components and revealing six new low-optical-depth components.
Broad absorption in the pulsar-off spectrum against extended \hii\ region emission is resolved into four components along the pulsar sight line, demonstrating subbeam structure in OH-bearing gas.
Resolved components exhibit subsonic to mildly supersonic one-dimensional turbulent velocities relative to the cold neutral medium sound speed, whereas unresolved blends overestimate these by factors of 2--29.
Comparison with interferometric OH optical-depth line widths measured against extended continuum sources suggests line blending remains significant at several tens of arcseconds.
Departures from local thermodynamic equilibrium (LTE) in the OH excitation are common, with 54\% of components deviating from the LTE 1667/1665 optical depth ratio of 1.8, and this ratio systematically decreases toward the inner Galaxy.
In pulsar-off spectra, we detect broad OH emission ($\Delta v \sim 20$ \kms) coincident with \hi\ but without CO, implying $N$(H$_2$)$\sim1.5\times10^{21}$ cm$^{-2}$ and supporting a CO-dark molecular gas reservoir in the outer Galaxy. No comparable broad component appears in the inner Galaxy.
OH emission at the local velocity without corresponding absorption toward the pulsar indicates warm ($T_{\rm ex} \gtrsim 19.8$ K) or clumpy OH gas.
These results demonstrate pulsar phase-resolved spectroscopy as a powerful probe of subbeam structure and molecular gas conditions.

\end{abstract}




\section{Introduction} 
\label{sec:intro}

Pulsars have been used as unique background sources for atomic hydrogen (\hi) absorption studies for more than four decades. 
Measurements of \hi\ absorption spectra against the pulsar, and the \hi\ emission spectra within the telescope beam (when the pulsar is off) have been widely used to constrain pulsar kinematic distances and Galactic electron density models \citep[e.g.,][]{1979A&A....77..204W,
1995ApJ...447..204W,1990AJ....100..743F,2001MNRAS.322..715J,2008ApJ...674..286W}, characterize the cold neutral medium (CNM) along Galactic sightlines \citep[e.g.,][]{2010ApJ...720..415S,2021ApJ...911L..13L,2025ApJS..278...13L}, and enable the study of tiny-scale atomic structure (TSAS) in the interstellar medium (ISM) on astronomical unit scales through temporal variability of absorption profiles \citep[e.g.,][and references within 
\citealp{2018ARA&A..56..489S}]{2003MNRAS.341..941J,2010ApJ...720..415S, 2021ApJ...911L..13L,2025ApJS..278...13L}. 
\hi\ absorption, particularly toward compact radio sources, can also constrain associations between radio sources and supernova remnants \citep[e.g.][]{2026SciBu..71.3609L}.

For molecular gas, the 18 cm $\Lambda$-doubling transitions of ground-state hydroxyl (OH) provide powerful diagnostics across a wide range of astrophysical environments \citep[e.g.][]{2003ApJ...585..823L}. 
OH is a well-established tracer of maser activity in star-forming regions and around evolved stars \citep[e.g.,][]{1999MNRAS.308..683C,2015A&A...582A..68E}, as well as in supernova remnants and \hii\ regions \citep[e.g.,][]{1997AJ....114.2058G,1998MNRAS.297..215C}. 
In the extended ISM, OH traces both dense molecular gas and more diffuse molecular environments, including CO-dark gas where CO emission is absent \citep[e.g.,][]{2015AJ....149..123A,2016ApJ...819...22X,2018ApJS..235....1L,2018A&A...618A.159R,2019ApJ...883..158B,2021ApJ...914...72B,2025A&A...700A.171R}.
CO-dark gas refers to regions where molecular hydrogen (H$_2$) persists through self-shielding and dust shielding, while CO is photodissociated or too weak to produce detectable rotational-line emission, leaving ionized carbon as the dominant carbon-bearing species \citep{2010ApJ...716.1191W}.
OH measurements provide a complementary view of the molecular ISM, particularly in regimes where traditional CO tracers become inefficient.

Pulsars, despite their relatively low 18 cm flux densities (a few to a few hundred mJy averaged over the pulse profile), are ideal background sources for OH studies due to their subarcsecond angular sizes and intrinsic on/off modulation within each rotational period. 
However, OH measurements toward pulsars remain extremely rare, with only three sources reported to-date observed in OH absorption or pulsar-stimulated OH emission \citep[][]{2003ApJ...592..953S,2005Sci...309..106W,2008ApJ...677..373M}, namely, PSR~J1852$+$0031 (B1849$+$00), J1644$-$4559 (B1641$-$45), and J1721$-$3532 (B1718$-$35). 
These earlier observations were limited by relatively coarse velocity resolution ($\gtrsim 0.44$ \kms) and short integration times, resulting in optical-depth rms noise levels $\gtrsim 0.01$ and leaving the detailed properties of the OH gas largely unexplored. 
OH optical-depth profiles depend strongly on the angular size of the background sources; 
pulsar-based measurements reveal systematically narrower line widths than those obtained toward supernova remnants along the same line of sight \citep[e.g.][]{2003ApJ...592..953S,2005Sci...309..106W,2008ApJ...677..373M}. 
High-sensitivity, high-velocity-resolution OH observations toward pulsars are therefore essential for accurately probing the structure and physical conditions of molecular gas in the ISM.

In this paper, we present the first high-sensitivity, high-velocity-resolution OH main-line measurements toward PSR~J1644$-$4559 ($l=$339.193, $b=-0.195$), located in the inner Galactic plane, using the ultra-wideband low-frequency receiver (UWL) on Murriyang, the CSIRO's Parkes Radio Telescope \citep{2020PASA...37...12H}. 
Similar to \hi, pulsar phase-resolved spectroscopy with the UWL enables simultaneous measurements of OH optical-depth spectra at $\sim$0\arcsec.03 angular resolution toward the pulsar \citep{2025ApJS..278...13L}, along with pulsar-off spectra averaged over the telescope beam at 12.4\arcmin.
This technique enables a joint analysis of molecular gas in both absorption and emission, providing a unique probe of the ISM structure along this fourth-quadrant sight line.

This paper is organized as follows. 
Section~\ref{sec:obs} describes the observations and data reduction. 
Section~\ref{sec:results} presents the pulsar-off spectra, along with Gaussian decomposition, excitation temperature estimates, and column density calculations of the OH optical-depth components.   
Section~\ref{sec:discussion} discusses the implications of the pulsar-off spectra and the derived physical properties of the optical-depth components. 
The main conclusions are summarized in Section~\ref{sec:concl}.

\section{Observations and Data Reduction} 
\label{sec:obs}

The OH $^2\Pi_{3/2}$, $J=3/2$ ground-state main lines at rest frequencies of 1665.402 and 1667.359 MHz were simultaneously observed using the UWL in baseband mode over subband 7 (1600--1728 MHz) via the MEDUSA testing interface. 
The baseband data were processed with the \texttt{DSPSR} package \citep{2011PASA...28....1V} to produce pulsar-folded data products with 128 phase bins and 262144 frequency channels across a 128 MHz bandwidth, corresponding to a velocity resolution of $\sim 0.088$ \kms\ at 1666 MHz. 
For subsequent OH spectral analysis, an 8 MHz window centered at 1666 MHz was extracted, following the approach of \citet{2025RAA....25b5007L}. 
Flux calibration was performed as described in \citet{2025ApJS..278...13L}. 
Radio-frequency interference was identified and excised using \texttt{pazi} within \textsc{psrchive} \citep{2012AR&T....9..237V}. 
The total integration time for each main line is $\sim$71.6 hr.
At 1666 MHz, the Parkes beam solid angle at the FWHM is $\sim12.4\arcmin$ \citep{2020PASA...37...12H,2022MNRAS.512.3345D}.
Although the OH satellite lines at 1612.231 and 1720.530 MHz were recorded simultaneously, this paper focuses on the analysis of the 1665 and 1667 MHz main lines to characterize the physical properties of the OH gas in the diffuse ISM. This is because the satellite lines commonly exhibit strong non-LTE behavior with large variations in excitation temperature, rendering unreliable estimation of physical parameters such as column density \citep[e.g.][]{2022MNRAS.512.3345D}. 
A detailed excitation modeling study utilizing all four ground-state transitions will be presented in a future paper.

\section{Results}
\label{sec:results}

\subsection{OH Main-line Optical-depth Spectra}

The flux-calibrated data at frequencies $\nu$, with flux density $S_{\nu}$, are converted to main beam brightness temperature $T_{\rm b}$ assuming the emission fills the Parkes beam 
\begin{equation}
T_{\rm b} =\frac{S_{\nu}}{G_{\rm mb}},  
\end{equation}
where $G_{\rm mb} = \frac{2k\Omega}{\lambda^2}$ is the main-beam gain, with $\Omega$ the beam solid angle at the FWHM. 
For the Parkes UWL, $G_{\rm mb} =$1.15 Jy K$^{-1}$ at 1666 MHz \citep{sadh2025hydroxyl}.
The radiative–transfer equations for the pulsar‐on ($T_\mathrm{\rm b}^\mathrm{ON}$) and pulsar‐off ($T_\mathrm{\rm b}^\mathrm{OFF}$) spectra are given by
\begin{subequations}\label{eq:rt_OH}
\begin{align}
T_{\rm b}^{\rm ON}(v) &= (T_{\rm ex}-T_{\rm bg})\left(1-e^{-\tau_1(v)}\right) \notag\\
&\quad - T_{\rm psr}\left(1-e^{-\tau(v)}\right) + T_{\rm psr} + T_{\rm bg},
\label{eq:rt_OH_on}\\
T_{\rm b}^{\rm OFF}(v) &= (T_{\rm ex}-T_{\rm bg})\left(1-e^{-\tau_1(v)}\right) + T_{\rm bg}.
\label{eq:rt_OH_off}
\end{align}
\end{subequations}

\noindent where $T_\mathrm{psr}$ represents the pulsar continuum brightness temperature and $\tau(v)$ denotes the optical-depth profiles along the pulsar pencil beam, while $T_\mathrm{ex}$, $T_\mathrm{bg}$, and $\tau_1(v)$ are the beam-averaged excitation temperature, beam-averaged background brightness temperature, and optical-depth profile across the Parkes beam, respectively. 
We note here that this formulation assumes that all continuum emission in the telescope beam originates from behind all of the OH-bearing gas (including that behind the pulsar), but that we revisit this assumption explicitly in Section~\ref{sec:gauss_tex_n}. 

The pulsar-on spectrum is obtained by averaging the spectra within the on-pulse phase bins, weighted by the square of the pulse intensity, while the pulsar-off spectrum is constructed by averaging all off-pulse phase bins. 
Pulsar-on and -off spectra were constructed for each 10 s subintegration. 
Doppler corrections were applied to each 10 minute integration using the \texttt{ugdoppvel} IDL routine. 
The spectra were then resampled onto a common local standard of rest (LSR) velocity grid and averaged to produce the final OH spectra.
Based on our 19-epoch OH observations with the specific dates and times detailed in \citet{2025ApJS..278...13L}, the Doppler correction toward PSR~J1644$-$4559 is required at least every one hour to ensure that any residual broadening of the narrow absorption features due to Doppler drift or velocity resampling is smaller than the spectral resolution of $\sim0.088$ \kms.

\begin{figure*}
\centering
\includegraphics[width=0.99\linewidth]{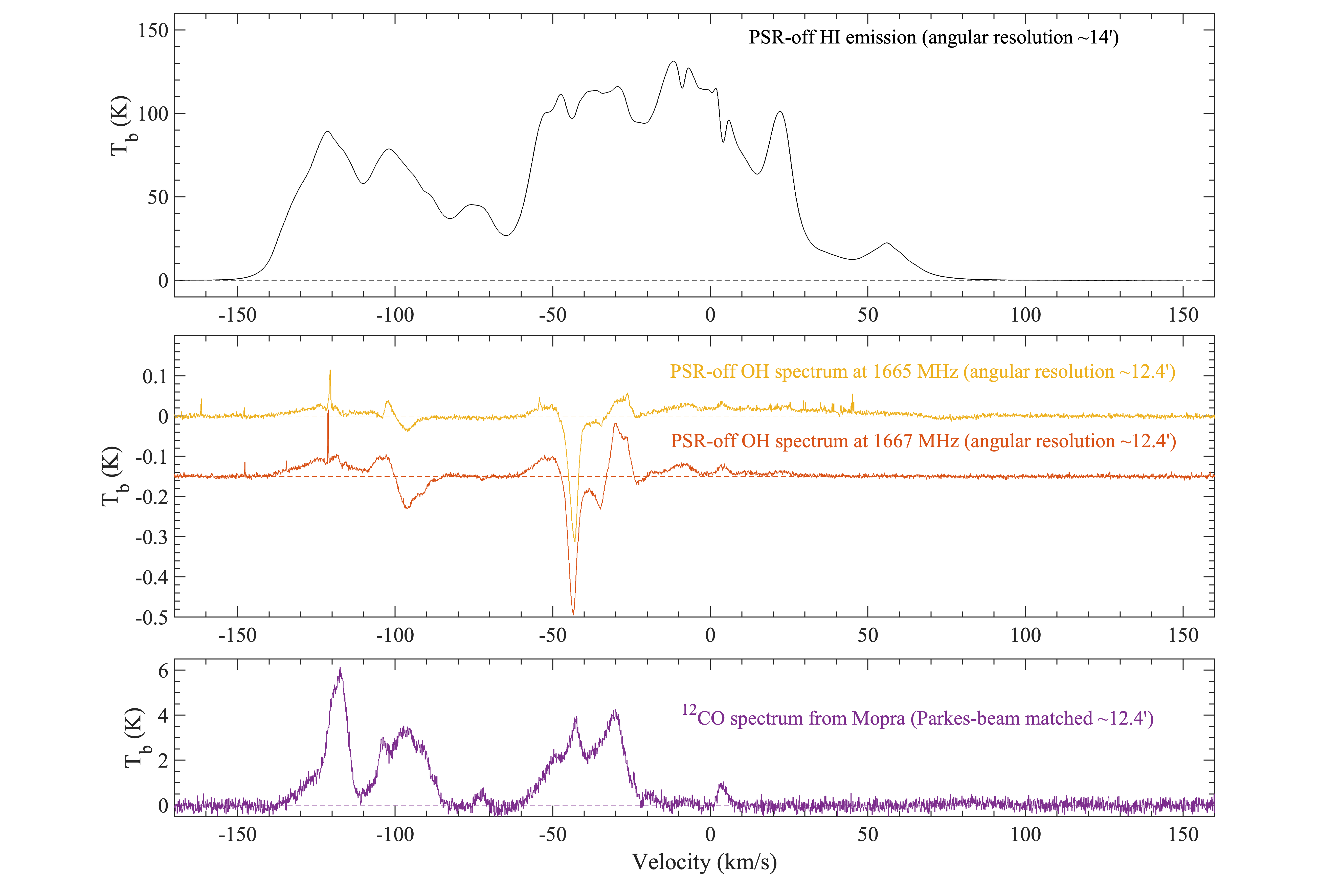}
\caption{Top: pulsar-off \hi\ emission toward PSR~J1644$-$4559 obtained with the Parkes UWL from \citet{2025ApJS..278...13L}.
Middle: pulsar-off OH main-line spectra at 1665 MHz (yellow) and 1667 MHz (red) toward PSR~J1644$-$4559 observed with the Parkes UWL. 
Bottom: baseline ripple-corrected $^{12}$CO emission from the Mopra Southern Galactic Plane CO Survey at the same position, convolved to match the Parkes beam.
The spectrum has a velocity resolution of 0.1 \kms.
A detailed description of baseline removal is provided in Appendix~\ref{sec:CO_blrm}.
(Note that the CO data are used only as a tracer for the presence of molecular gas, and no quantitative analysis is based on the CO line intensities).
} 
\vspace{0.2cm}
\label{fig:blrm_tau_blrm_psroff} 
\end{figure*}

\begin{figure*}
\centering
\includegraphics[width=0.99\linewidth]{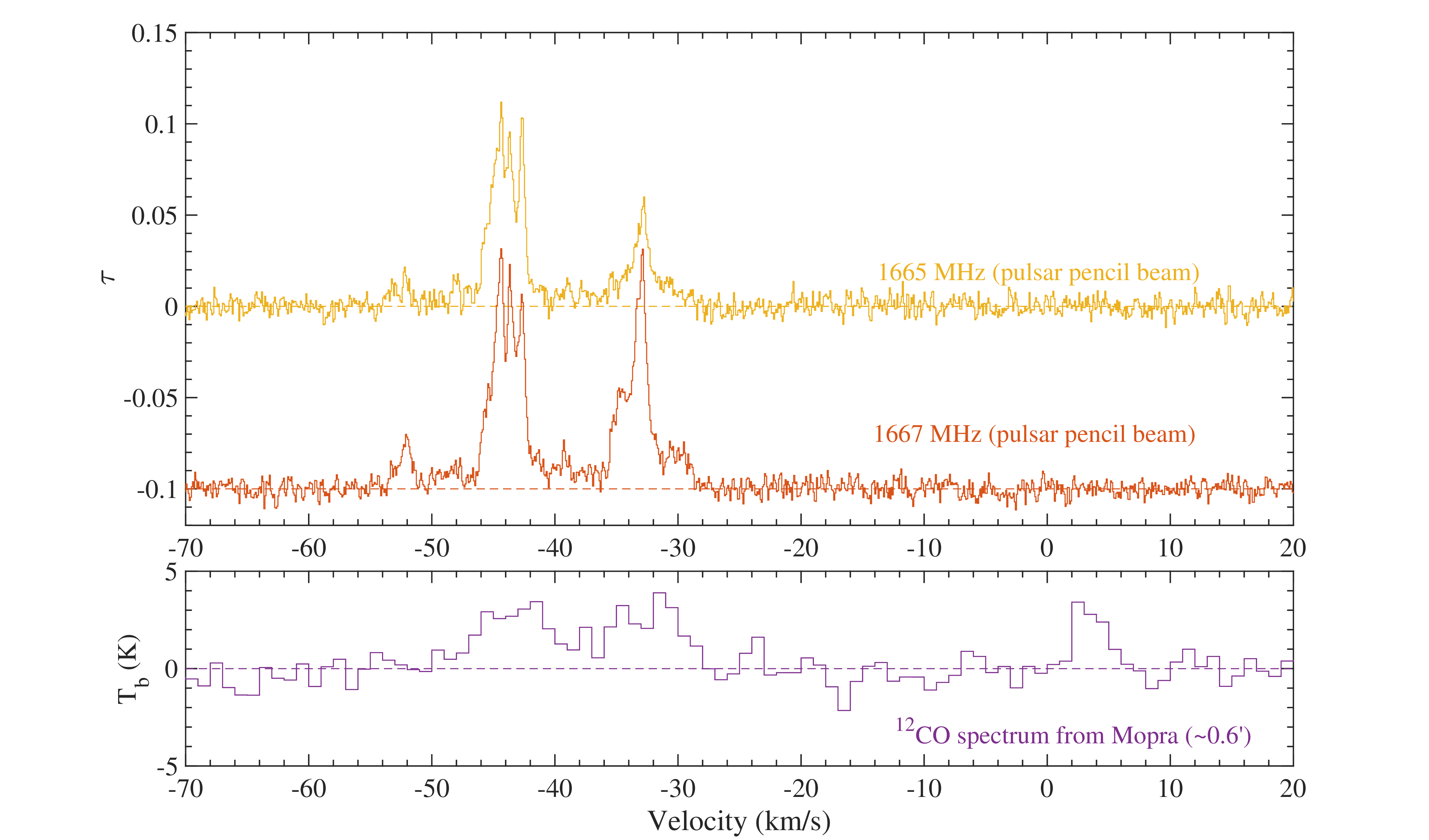}
\caption{\textit{Top}: optical-depth spectra toward PSR~J1644$-$4559 for the OH main-line transitions at 1665 MHz (yellow) and 1667 MHz (red), with the latter offset by 0.1. The dashed lines indicate $\tau = 0$ (yellow) and $\tau = -0.1$ (red). 
\textit{Bottom}: $^{12}$CO emission from the Mopra Southern Galactic Plane CO Survey \citep{2023PASA...40...47C} at the position ($l=$339.194, $b=-0.194$) nearest to the pulsar ($l=$339.193, $b=-0.195$) extracted from a single pixel with an angular resolution of $\sim0.6'$. To improve the signal-to-noise ratio of the faint CO emission components, we utilized the data cubes smoothed to a velocity resolution of 1.0~\kms. 
Note that the velocity axis here is focused on the range from $-70$ to $20$ \kms\ to clearly resolve the narrow optical-depth components, representing a zoomed-in view relative to the full baseline range shown in Figure~\ref{fig:blrm_tau_blrm_psroff}.} 
\vspace{0.2cm}
\label{fig:tau_OH_CO} 
\end{figure*}

For each observing epoch $i$ ($i=1,\ldots,19$), the OH absorption spectrum toward the pulsar is derived from
\begin{align}
 &e^{-\tau^{(i)}(v)} =\frac{T_\mathrm{\rm b}^{(i)\mathrm{,ON}}(v)-T_\mathrm{\rm b}^{(i)\mathrm{,OFF}} (v)}{T^{(i)}_\mathrm{psr} (v)}.  
\label{eq:abs}
\end{align}
Although subtracting $T_\mathrm{\rm b}^{(i)\mathrm{,OFF}}$ from $T_\mathrm{\rm b}^{(i)\mathrm{,ON}}$ removes most instrumental bandpass structures, 
the pulsar continuum is not perfectly flat across the band. 
$T^{(i)}_\mathrm{psr}$ therefore is modeled and determined by fitting a first-order polynomial to the line-free channels of the difference spectrum, $T_\mathrm{\rm b}^{(i)\mathrm{,ON}}(v)-T_\mathrm{\rm b}^{(i)\mathrm{,OFF}} (v)$, over the velocity intervals [$-70$, $-55$] and [$-26$, 20] \kms\ for each observing epoch. 
The best-fit results of $T_\mathrm{psr}(v)$ for the OH main-line transitions across all 19 epochs are listed in Appendix~\ref{sec:blrm_Tpsr}.
The optical depth for each observing epoch $i$ is obtained as $\tau^{(i)}(v) = -\log{[e^{-\tau^{(i)}(v)}]}$. 
The final optical-depth spectrum $\tau(v)$ was obtained by averaging $\tau^{(i)}(v)$ across the 19 epochs.
We conduct our analysis directly in terms of $\tau(v)$. 
Although the logarithmic transformation distorts the Gaussian noise statistics, this effect is negligible in our case, given that all measured OH optical depths are optically thin, with $\tau(v)<$0.1, so that $\tau(v) \approx 1-e^{-\tau(v)}$.
The resulting OH optical-depth spectra at 1665 and 1667 MHz are shown in the top panel of Figure~\ref{fig:tau_OH_CO}.

\subsection{Baseline Removal for Pulsar-off Spectra}
\label{sec:baseline_off}

The pulsar-off spectra contain weak, broad OH emission and absorption that span a substantial fraction of the bandpass. 
As illustrated by \citet{2021ApJ...914...72B}, such broad, low-level OH structures are particularly sensitive to baseline modeling, making it challenging to distinguish astrophysical signals from residual bandpass structure. 
An overly aggressive baseline model can partially or entirely remove the broad OH signal of interest. 
To obtain reliable pulsar-off profiles, we performed baseline-removal tests independently for each OH main-line transition (1665 and 1667 MHz) and for each polarization (XX and YY), using two baseline functions (low-order polynomials and Fourier series).

For each transition and polarization, we defined the ``line'' velocity range as $-150$ to 60 \kms, guided by the \hi\ emission profile obtained simultaneously with Parkes \citep{2025ApJS..278...13L} and the $^{12}$CO emission profile from the Mopra Southern Galactic Plane CO Survey \citep{2023PASA...40...47C}, as shown in Figure~\ref{fig:blrm_tau_blrm_psroff}.
The Mopra CO spectrum was obtained by taking a 2D Gaussian-weighted spatial average of the Mopra $^{12}$CO data cube centered on the pixel $(l=339.194^\circ, b=-0.194^\circ)$ closest to the pulsar position, to match the Parkes beam.
The 2D Gaussian kernel has a FWHM of $\theta{_{\rm kernel}}=\sqrt{\theta{_{\rm Parkes}}^2-\theta{_{\rm Mopra}}^2}$, where $\theta{_{\rm Parkes}}=12.4'$ and $\theta{_{\rm Mopra}}=0.6'$ are the Parkes and Mopra beam FWHMs, respectively.

The baseline-fitting regions were defined by the channels outside of the ``line'' velocity intervals containing at least $\sim$1700 channels in each spectrum. 
We performed fitting trials using low-order polynomials (orders 1--4) and Fourier series (1--4 harmonics), while iteratively adjusting the baseline regions and subtracting the resulting baseline models from the full spectra. 
The optimal baseline solution for each transition was determined based on three criteria: (1) consistent baseline-subtracted spectra in XX and YY quantified by a minimal rms of their difference in the line window, (2) the minimum rms of the residual in the baseline windows, and (3) no artificial large-scale curvature introduced in the line region. 

Appendix~\ref{sec:blrm_comp} presents the optimal baseline-fitting results for the pulsar-off spectra at 1665 and 1667 MHz. 
Figure~\ref{fig:psroff_blrm_comp_mainline} shows a comparison of the pulsar-off spectra before and after baseline removal for both transitions in each polarization. 
The baseline-subtracted XX and YY spectra, together with their difference spectrum, are displayed in Figure~\ref{fig:psroff_blrm_del}.
The final baseline-corrected pulsar-off OH spectra, obtained using the optimal Fourier-series fit with three harmonics, are presented in Figure~\ref{fig:blrm_tau_blrm_psroff}.
The narrow spikes over the velocity range $\sim$25 to 46 \kms\ at 1665 MHz are caused by RFI
(RFI-contaminated regions were excluded from both the baseline fitting and all subsequent scientific analyses).
The resulting rms noise level of the pulsar-off spectra is $\sim$3 mK at a velocity resolution of 0.088 \kms.

\subsection{Gaussian Decomposition, Excitation Temperature Estimation, and Column Density Calculation}
\label{sec:gauss_tex_n}

The optical-depth profile for each OH main-line transition is further decomposed into $N$ Gaussian components
\begin{equation}
\tau (v)= \sum_{n=1}^{N} \tau_{0,n} \cdot e^{- 4 \ln{2} \left(v-v_{0,n}\right)^2/ \Delta v_{0,n}^2},
\label{e:tau_abs}
\end{equation}
\noindent where $\tau_{0,n}$, $v_{0,n}$, $\Delta v_{0,n}$ are the peak optical depth, central velocity, and FWHM for the $n$th component, respectively. 
The central velocities of the features in the 1665 and 1667 MHz optical-depth profiles are close together, enabling a joint identification of Gaussian components.

The number of Gaussian components was determined iteratively from the combined 1665 and 1667 MHz optical-depth profile ($\tau_{\rm sum}$). 
Components were identified manually and added sequentially until no clear Gaussian-like structure remained in the residual spectrum and the residual fluctuations within the OH velocity range were comparable to those in the line-free channels. 
We found that at least 13 Gaussian components are required to fit $\tau_{\rm sum}$. 
As an independent test of the decomposition, we also applied \texttt{Gausspy+} \citep{2019A&A...628A..78R} to $\tau_{\rm sum}$, which identified 14 components, including an additional component at $\sim-32$ \kms, while the other 13 components are consistent with our manual decomposition.
The 13- and 14-component decompositions of $\tau_{\rm sum}$, and of the individual 1667 and 1665 MHz optical-depth spectra, $\tau_{67}$ and $\tau_{65}$, respectively, are illustrated in Figure~\ref{fig:BIC_comp}.
The best-fit parameters from $\tau_{\rm sum}$ serve as initial guesses for independent fits to $\tau_{67}$ and $\tau_{65}$.
$v_{0,n}$ and $\Delta v_{0,n}$ are tightly constrained to within $\pm 0.1$ \kms\ and $\pm$7\% of their initial values, respectively, while $\tau_{\rm 0}$ was allowed to vary between 0.01 and 100 times its initial estimate.

\begin{figure*}
\centering
\includegraphics[width=0.496\linewidth]{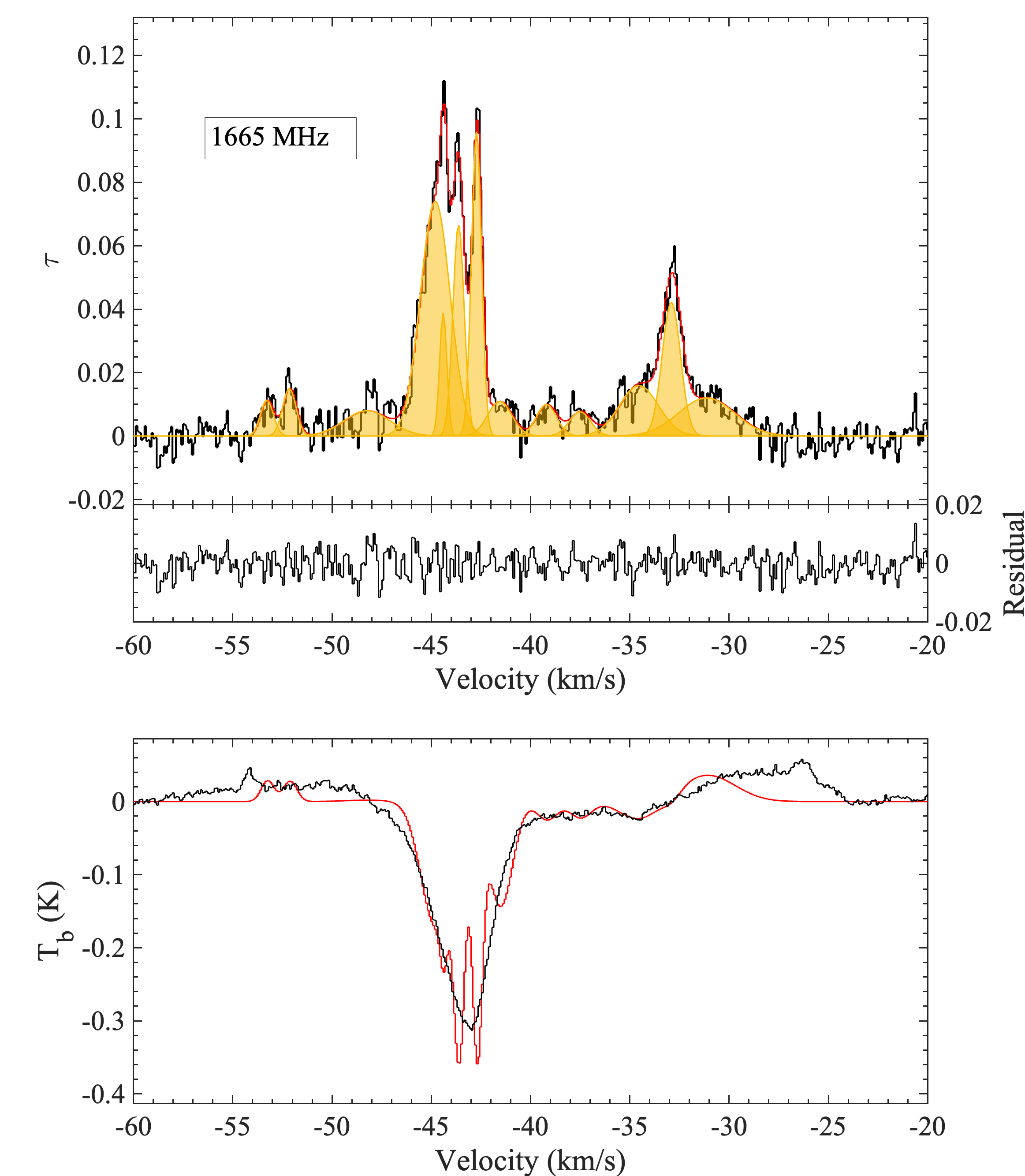}
\includegraphics[width=0.496\linewidth]{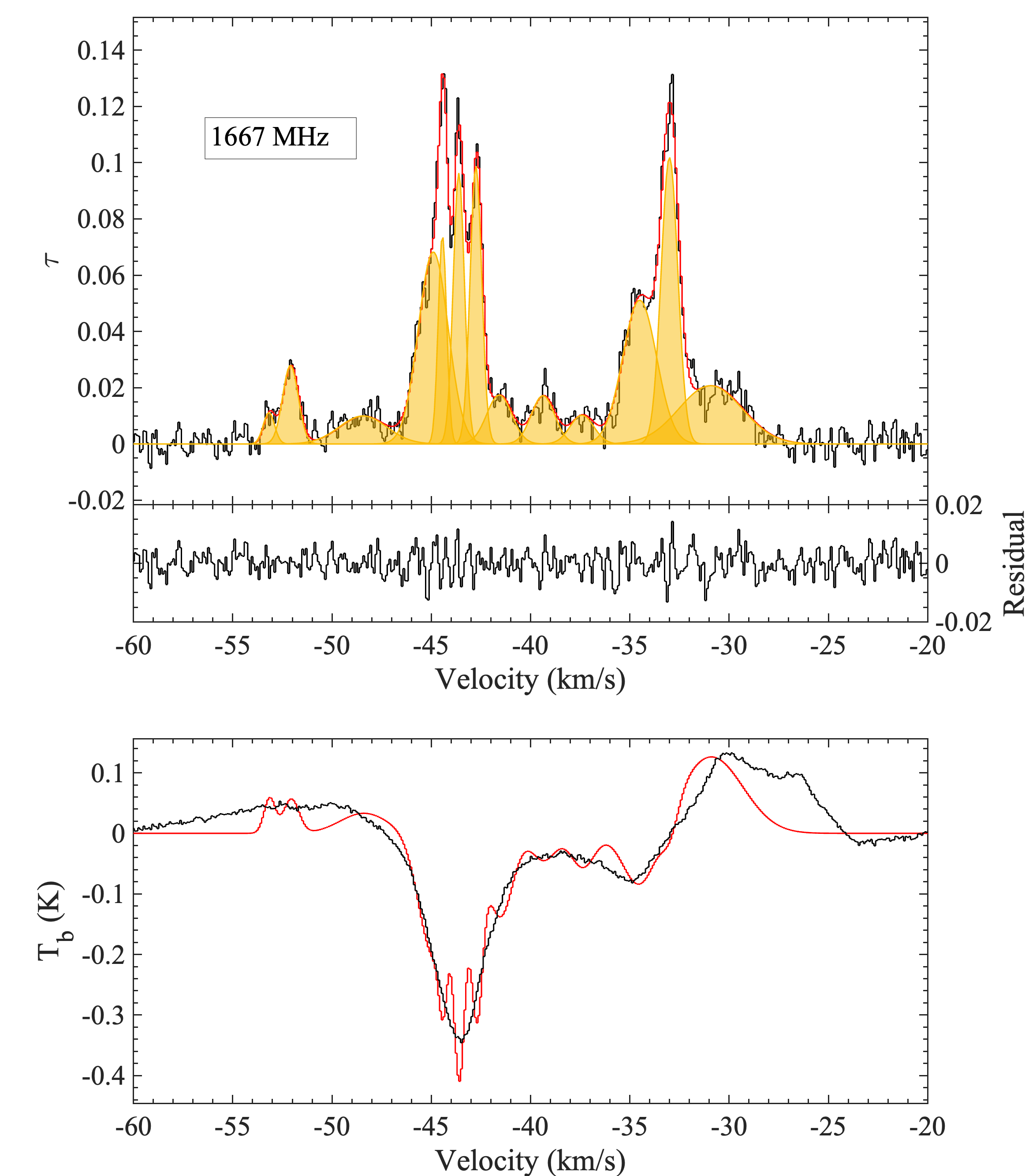}
\caption{Left three panels: \textit{Top}: optical-depth spectrum of the 1665 MHz transition (black), together with the best-fitting result (red) and decomposed Gaussian components (yellow). 
\textit{Middle}: residuals of the optical-depth fitting. 
\textit{Bottom}: pulsar-off spectrum after subtraction of the background continuum contribution $T_{\rm bg}$ (black) and the profile derived from the best-fitting excitation temperatures (red). 
Right three panels: same as the left panels, but for the 1667 MHz transition.
} 
\vspace{0.2cm}
\label{fig:tau_psroff_fit} 
\end{figure*}

To investigate the statistical significance of the additional Gaussian component and avoid overfitting, we used the Bayesian information criterion (BIC; \citealp{1978AnSta...6..461S}) 
to compare the 13- and 14- component models. 
Table~\ref{tab:BIC_comparison} 
summarizes the residual sum of squares (RSS) and BIC values for both the 13- 
and 14-component fits across $\tau_{\rm sum}$, $\tau_{67}$, 
and $\tau_{65}$.
The RSS values of the 13- and 14-component fits are similar for all three spectra. 
Differences in BIC of $0$--$2$, $2$--$6$, $6$--$10$, and $\geq10$ are generally interpreted as weak, positive, strong, and very strong evidence, respectively, in favor of the model with the lower BIC \citep[][and references therein]{2024MNRAS.534..978M}. 
For $\tau_{\rm sum}$, the corresponding BIC difference for the 13- and 14-component fits is only $\sim0.5$ and therefore provides no strong preference for either model. 
The additional component is primarily supported by the 1667 MHz spectrum, whereas the 1665 MHz spectrum favors the 13-component model. 
We therefore adopt the simpler 13-component model as our fiducial decomposition to avoid potential overfitting.
The resulting Gaussian parameters for both transitions are summarized in Table~\ref{tab:gauss}, and the corresponding fits are shown in the top panels of Figure~\ref{fig:tau_psroff_fit}.

Following \citet{2003ApJ...586.1067H}, we treat $T_{\rm b}^{\rm OFF}(v)$ as the expected brightness temperature and assume $\tau_1(v)=\tau(v)$ to constrain the OH excitation temperature using Equation~\ref{eq:rt_OH_off}.
The maximum $T_{\mathrm{bg}}$ is estimated by assuming that all background continuum lies behind the OH clouds, including contributions from Galactic continuum emission, $T_{\rm gal}$, and the cosmic microwave background (CMB), $T_{\rm CMB}$.
We adopted the continuum maps from the SPLASH \citep{2022MNRAS.512.3345D} survey at 1666 MHz to estimate the combined Galactic and CMB temperature, noting that these maps are calibrated to a main-beam temperature scale (with an estimated beam FWHM of 15.5\arcmin) and include the 2.73 K CMB.
At $(\ell,b)=(339.20^\circ,-0.20^\circ)$, corresponding to the pixel nearest the pulsar position $(339.193^\circ,-0.195^\circ)$, we obtain $T_{\rm gal}+T_{\rm CMB}=16.5$ K, which we adopt as an upper limit on the background temperature ($T_{\mathrm{bg}}^{\rm max}$). 
The \hii\ region G339.109$-$00.233 lies beyond the pulsar with a kinematic distance of $\sim6.7$ kpc \citep{2005Sci...309..106W} and its continuum contribution within the telescope beam is included in $T_{\mathrm{bg}}^{\rm max}$. 
We emphasize that $T_{\mathrm{bg}}^{\rm max}$ represents the continuum integrated along the entire line of sight and does not describe the actual distribution of the continuum emission with distance.

Assuming $T_{\mathrm{bg}}=T_{\mathrm{bg}}^{\rm max}$, we derive the excitation temperature $T_{\mathrm{ex}}^{\rm lim}$ for each component by performing least-squares fits to Equation~\ref{eq:rt_OH_off}.
The resulting values are listed in Table~\ref{tab:gauss}, and the corresponding best-fit models are shown in the lower two panels of Figure~\ref{fig:tau_psroff_fit}.
For comparison, we also adopt a representative value of $T_{\mathrm{ex}}^{\rm ref} = 3.4$ K, corresponding to the peak of the fitted lognormal excitation temperature distribution derived from OH optical depth toward 44 extragalactic continuum sources by \citet{2018ApJS..235....1L}, and derive the OH properties under this assumption.
This literature-based value serves as a reference case and represents a lower bound on the excitation temperature for most components.
The only exception is component 8 at 1665 MHz, for which $T_{\mathrm{ex}}^{\rm lim}$$\sim$3.4$\pm$2.1. 
Both assumptions on excitation temperature estimates are propagated through the subsequent analysis.

For each Gaussian component, the OH column density is calculated using
\begin{equation}
\begin{aligned}
N(\mathrm{OH}) &=C_0T_{\mathrm{ex}}\int\tau dv,\\
&=1.064 \cdot T_{\mathrm{ex}}\cdot C_0 \cdot\tau_0 \cdot\Delta v_0,  
\end{aligned}
\end{equation}
The coefficient $C_0$ is $2.24 \times 10^{14}$ and $4.00 \times 10^{14}$ cm$^{-2}$\,K$^{-1}$\,(km\,s$^{-1}$)$^{-1}$ for the 1667 and 1665 MHz transitions, respectively. 
The estimated OH column densities $N(\mathrm{OH})$ for each component are listed in Table~\ref{tab:gauss}. 
The $1\sigma$ uncertainties in the excitation temperatures and column densities were derived using 10,000 trials of Monte Carlo simulation, assuming Gaussian probability density distributions for the fitted optical-depth parameters.

\setlength{\tabcolsep}{1.5pt}
\begin{deluxetable*}{ccccccccccccc}
\tablecaption{Gaussian Decomposition Results for OH Main-line Optical-depth Spectra toward PSR~J1644$-$4559\label{tab:gauss}}
\tablewidth{0.1pt}
\tabletypesize{\tiny}
\tablehead{
\colhead{Comp.} &
\multicolumn{6}{c}{1667 MHz} &
\multicolumn{6}{c}{1665 MHz} \\
\cmidrule(lr){2-7}\cmidrule(lr){8-13}
\colhead{ } &
\colhead{$\tau_0$} &
\colhead{$v_{0}$} &
\colhead{$\Delta v_{0}$} &
\colhead{$T_{\rm ex}^{\rm lim}$} &
\colhead{$N({\rm OH})^{\rm ref}$} &
\colhead{$N({\rm OH})^{\rm lim}$}  &
\colhead{$\tau_0$} &
\colhead{$v_{0}$} &
\colhead{$\Delta v_{0}$} &
\colhead{$T_{\rm ex}^{\rm lim}$} &
\colhead{$N({\rm OH})^{\rm ref}$} &
\colhead{$N({\rm OH})^{\rm lim}$} \\
\colhead{} &
\colhead{} &
\colhead{(\kms)} &
\colhead{(\kms)} &
\colhead{(K)} &
\colhead{($10^{14}$ cm$^{-2}$)} &
\colhead{($10^{14}$ cm$^{-2}$)} &
\colhead{} &
\colhead{(\kms)} &
\colhead{(\kms)} &
\colhead{(K)} &
\colhead{($10^{14}$ cm$^{-2}$)} &
\colhead{($10^{14}$ cm$^{-2}$)}
}
\startdata 
1 & $0.011 \pm 0.002$ & $-53.18 \pm 0.09$ & $0.7 \pm 0.2$ & $21.7 \pm 1.3$ & $0.06 \pm 0.02$ & $0.4 \pm 0.1$ & $0.011 \pm 0.002$ & $-53.28 \pm 0.08$ & $0.8 \pm 0.2$ & $19.0 \pm 1.0$ & $0.13 \pm 0.04$ & $0.7 \pm 0.2$ \\
2 & $0.028 \pm 0.002$ & $-52.09 \pm 0.04$ & $0.9 \pm 0.1$ & $18.5 \pm 0.2$ & $0.21 \pm 0.03$ & $1.1 \pm 0.2$ & $0.015 \pm 0.002$ & $-52.15 \pm 0.06$ & $0.8 \pm 0.2$ & $18.4 \pm 0.3$ & $0.17 \pm 0.04$ & $0.9 \pm 0.2$ \\
3 & $0.010 \pm 0.001$ & $-48.4 \pm 0.2$ & $2.8 \pm 0.5$ & $19.8 \pm 0.6$ & $0.23 \pm 0.05$ & $1.3 \pm 0.3$ & $0.008 \pm 0.001$ & $-48.2 \pm 0.2$ & $2.7 \pm 0.6$ & $16.7 \pm 0.6$ & $0.31 \pm 0.08$ & $1.6 \pm 0.4$ \\
4 & $0.068 \pm 0.006$ & $-44.9 \pm 0.2$ & $1.8 \pm 0.2$ & $13.5 \pm 0.5$ & $1.0 \pm 0.2$ & $3.9 \pm 0.7$ & $0.074 \pm 0.005$ & $-44.8 \pm 0.2$ & $1.8 \pm 0.2$ & $14.2 \pm 0.3$ & $1.9 \pm 0.3$ & $7.9 \pm 1.2$ \\
5 & $0.07 \pm 0.01$ & $-44.44 \pm 0.01$ & $0.5 \pm 0.1$ & $14.7 \pm 0.9$ & $0.30 \pm 0.06$ & $1.3 \pm 0.3$ & $0.04 \pm 0.01$ & $-44.40 \pm 0.02$ & $0.4 \pm 0.1$ & $14.5 \pm 1.7$ & $0.24 \pm 0.08$ & $1.0 \pm 0.4$ \\
6 & $0.10 \pm 0.01$ & $-43.61 \pm 0.02$ & $0.7 \pm 0.1$ & $12.8 \pm 0.7$ & $0.51 \pm 0.09$ & $1.9 \pm 0.4$ & $0.07 \pm 0.01$ & $-43.63 \pm 0.02$ & $0.7 \pm 0.1$ & $11.9 \pm 1.3$ & $0.6 \pm 0.2$ & $2.2 \pm 0.8$ \\
7 & $0.099 \pm 0.004$ & $-42.75 \pm 0.01$ & $0.68 \pm 0.04$ & $13.6 \pm 0.3$ & $0.55 \pm 0.04$ & $2.2 \pm 0.2$ & $0.096 \pm 0.004$ & $-42.72 \pm 0.01$ & $0.59 \pm 0.03$ & $13.0 \pm 0.4$ & $0.83 \pm 0.05$ & $3.2 \pm 0.2$ \\
8 & $0.017 \pm 0.002$ & $-41.6 \pm 0.1$ & $1.5 \pm 0.4$ & $8.6 \pm 1.1$ & $0.21 \pm 0.06$ & $0.5 \pm 0.2$ & $0.011 \pm 0.002$ & $-41.6 \pm 0.2$ & $1.4 \pm 0.4$ & $3.4 \pm 2.1$ & $0.23 \pm 0.07$ & $0.2 \pm 0.2$ \\
9 & $0.017 \pm 0.002$ & $-39.38 \pm 0.09$ & $1.4 \pm 0.3$ & $13.9 \pm 0.5$ & $0.19 \pm 0.04$ & $0.8 \pm 0.2$ & $0.010 \pm 0.002$ & $-39.2 \pm 0.1$ & $1.2 \pm 0.4$ & $14.0 \pm 0.8$ & $0.17 \pm 0.06$ & $0.7 \pm 0.3$ \\
10 & $0.010 \pm 0.002$ & $-37.4 \pm 0.1$ & $1.4 \pm 0.4$ & $11.0 \pm 1.0$ & $0.12 \pm 0.04$ & $0.4 \pm 0.2$ & $0.008 \pm 0.002$ & $-37.5 \pm 0.2$ & $1.3 \pm 0.5$ & $13.6 \pm 1.0$ & $0.14 \pm 0.06$ & $0.6 \pm 0.3$ \\
11 & $0.051 \pm 0.002$ & $-34.51 \pm 0.06$ & $2.0 \pm 0.2$ & $14.7 \pm 0.1$ & $0.83 \pm 0.07$ & $3.6 \pm 0.3$ & $0.016 \pm 0.002$ & $-34.6 \pm 0.3$ & $2.3 \pm 0.6$ & $14.9 \pm 0.3$ & $0.5 \pm 0.1$ & $2.3 \pm 0.7$ \\
12 & $0.102 \pm 0.004$ & $-33.00 \pm 0.01$ & $0.98 \pm 0.04$ & $16.1 \pm 0.1$ & $0.81 \pm 0.05$ & $3.8 \pm 0.2$ & $0.042 \pm 0.005$ & $-32.91 \pm 0.04$ & $1.1 \pm 0.1$ & $16.2 \pm 0.2$ & $0.7 \pm 0.1$ & $3.2 \pm 0.5$ \\
13 & $0.021 \pm 0.001$ & $-30.9 \pm 0.2$ & $3.7 \pm 0.4$ & $22.6 \pm 0.3$ & $0.63 \pm 0.07$ & $4.2 \pm 0.5$ & $0.012 \pm 0.001$ & $-31.1 \pm 0.4$ & $3.3 \pm 0.8$ & $19.5 \pm 0.4$ & $0.6 \pm 0.2$ & $3.3 \pm 0.9$ \\
\enddata
\tablecomments{Column (1): index of the decomposed OH absorption components. 
columns (2)--(4): peak optical depth, central velocity, and FWHM obtained from Gaussian fits to each OH optical-depth component at 1667 MHz, with $\pm1\sigma$ uncertainties. 
column (5): estimated excitation temperature at 1667 MHz, assuming the background continuum is located behind the OH clouds, with $\pm1\sigma$ uncertainty. 
column (6): OH column density estimated at 1667 MHz assuming a fixed excitation temperature of 3.4 K, with $\pm1\sigma$ uncertainty propagated from the Gaussian decomposition. 
column (7): OH column density estimated at 1667 MHz using the derived excitation temperature $T_{\rm ex}^{\rm lim}$, with $\pm1\sigma$ uncertainty propagated from the Gaussian decomposition and excitation temperature estimation. 
columns (8)--(13): same as columns (2)--(7), but for the 1665 MHz transition.}
\end{deluxetable*}

\section{Discussion}
\label{sec:discussion}

\subsection{Constraints on OH Emission in the Inner, Local, and Outer Galaxy} 
\label{sec:diffuse_oh_psroff}

\citet{2021ApJ...914...72B} detected broad, CO-dark OH emission spanning $\sim$150 \kms\ at brightness temperatures of $\sim$1--10 mK across nearly all velocities where \hi\ emission is present along sight lines through the outer Galaxy, with an rms noise of $\sim$0.3 mK at 1 \kms\ resolution. 
This finding suggests the existence of a thick disk of diffuse molecular gas that is not traced by $^{12}$CO, particularly in the outer Galaxy. 
\citet{2022MNRAS.512.3345D} attempted to detect such weak, broad emission in the fourth quadrant by stacking $\sim$100 hr of (nonbaselined) SPLASH data across $\sim$16 
deg$^2$, but no clear signal was detected.

Our pulsar-off OH spectra, together with the $^{12}$CO emission from the Mopra along a single sight line through both the inner and outer Galaxy in the fourth quadrant, provide an independent test for the presence of CO-dark diffuse OH emission that is less affected by baseline complications than the SPLASH stacking analysis. 
After smoothing to a velocity resolution of 1 \kms, our spectra reach an rms noise of $\sim$1 mK.
The smoothed OH spectra, together with the \hi\ and $^{12}$CO emission, are shown in Figure~\ref{fig:OH_smooth}.
For comparison, \citet{2021ApJ...914...72B} achieved $\sim$0.3 mK by averaging 100 hr of observations at two positions with the 20 m telescope at the Green Bank Observatory, and $\sim$0.3--0.8 mK by stacking up to 80 hr of the Green Bank Telescope data across multiple sight lines.
Although our sensitivity is modestly lower, it is sufficient to probe diffuse CO-dark OH emission at brightness temperatures of $\rm T_b \gtrsim 3$ mK at the $3\sigma$ level.

\subsubsection{Nondetection of Diffuse CO-dark OH Emission in the Inner Galaxy}
\label{sec:inner_gal}

At inner-Galaxy velocities ($\sim-150$ to $-20$ \kms), OH emission and absorption are detected from $\sim -140$ to $-85$ \kms\ and $-60$ to $-20$ \kms.
No significant broad emission or absorption is identified between $-85$ and $-60$ \kms\ at current sensitivity, as shown in the middle panel of Figure~\ref{fig:blrm_tau_blrm_psroff}. (Although we note a very weak absorption component in the 1667 MHz line at $\sim-72$ \kms, with a corresponding CO component in the Mopra data.)
The detected OH features are confined to specific velocity intervals rather than spanning the full inner-Galaxy velocity range, and all are associated with Mopra $^{12}$CO(J=1--0) emission. 
We therefore find no evidence for pervasive broad or CO-dark OH emission in the inner Galaxy along this line of sight. 

Several factors beyond sensitivity may contribute to this nondetection. 
First, the CO-dark molecular gas fraction is expected to be significantly lower in the inner Galaxy.
\citet{2013A&A...554A.103P} found that this fraction decreases from $\sim$80\% in the outer Galaxy at Galactocentric radii $\sim$10 kpc to $\sim$20\% at $\sim$4 kpc. 
The LSR velocity can be converted to Galactocentric distance using
\begin{equation}
R_{\rm gal} = R_{\odot}\left(1 + \frac{V_{\rm LSR}}{V_{\odot}\sin l \cos b}\right)^{-1}. 
\label{e:Rgal}
\end{equation}  
Adopting the same IAU-recommended values of $R_{\odot}=8.5$ kpc and $V_{\odot}=220$ \kms\ as \citet{2013A&A...554A.103P}, the LSR velocities from $-140$ to $-60$ \kms\ along this line of sight correspond to Galactocentric radii of $\sim$3.0--4.8 kpc, where the CO-dark gas fraction is at its lowest. 
In these regions, OH and CO are both expected to trace the bulk of the molecular gas, consistent with our observations.

Second, the detectability of OH emission depends sensitively on the contrast term $(T_{\rm ex}^{\rm OH}-T_{\rm bg})$ in Equation~\ref{eq:rt_OH_off}.
Toward the inner Galactic plane, $T_{\rm bg}$ increases and varies substantially due to strong Galactic synchrotron emission and the presence of various \hii\ regions and supernova remnants. 
With a similar Parkes beam size, the SPLASH continuum data show $T_{\rm bg}$ values ranging from 4.1 to 237.8 K over $|b|<3^{\circ}$ and $-28.15^{\circ}<l<10.25^{\circ}$ \citep{2022MNRAS.512.3345D}. 
Previous studies of OH main lines have found a broad range of excitation temperatures, $T_{\rm ex}^{\rm OH}\sim-6.3$ to 24.1 K from on-off observations toward continuum sources \citep[e.g.][]{2018ApJS..235....1L,2023PASA...40...15H}. 

Along the pulsar-off line of sight, the maximum $T_{\rm bg}$ within the Parkes beam is $\sim$16.5 K \citep{2022MNRAS.512.3345D}, assuming all the continuum emission lies behind the OH gas.
We adopt the minimum $T_{\rm bg}$ of 4.1 K from the SPLASH continuum data.
As discussed in Section~\ref{sec:excitation}, $T_{\rm ex}$ may also vary among OH components along the same line of sight.
Consequently, OH gas along the line of sight with excitation temperatures in the range $\sim 4.1$--16.5 K can coincide with comparable background continuum temperatures, leading to $|(T_{\rm ex}^{\rm OH}-T_{\rm bg})|< 1.0$ and thereby suppressing or entirely eliminating weak OH emission or absorption in the pulsar-off spectra, even where the gas is physically present. 

However, our single line-of-sight measurement cannot discern these contributions. 
Future deep OH observations toward multiple inner-Galaxy sight lines at sensitivities comparable to those of \citet{2021ApJ...914...72B} ($\lesssim$0.3 mK per 1 \kms\ channel) will be required to address this question.

\subsubsection{Detection and Constraints on OH-Bearing Gas in the Local Galaxy}
\label{sec:local_gal}

The pulsar-off spectra exhibit continuous broad OH emission over velocity ranges associated with either local or outer-Galaxy gas.
At local velocities ($\sim-20$ to $4$ \kms), emission features are detected with peak brightness temperatures of $\lesssim 40$ mK. 
Notably, while clear OH and $^{12}$CO emission is present at these local velocities in the pulsar-off spectra, as shown in the bottom panel of Figure~\ref{fig:blrm_tau_blrm_psroff}, no corresponding OH absorption is detected against the pulsar, as shown in the top panel of Figure~\ref{fig:tau_OH_CO}.
For the pulsar-off spectra, gas at local velocities is subject to the near-far kinematic distance ambiguity, resulting in two possible distance solutions: a near-side solution located in front of the pulsar and a far-side solution located beyond it. 
If the gas contributing to the pulsar-off spectra at local velocities is located in front of the pulsar (at $\sim-65$ \kms; \citealt{2025ApJS..278...13L}), this discrepancy between emission detected within the Parkes beam and the absence of absorption along the pulsar pencil beam can be explained by two scenarios: 
(1) the OH gas has sufficiently low optical depth to remain undetectable in absorption while still producing measurable emission, or
(2) the OH gas exhibits subbeam spatial structures that do not intersect the pulsar line of sight.  
We examine these possibilities below.

\paragraph{Scenario I: Low optical depth and elevated excitation temperature}

Assuming the optical-depth profiles along the pulsar pencil beam $\tau$ are the same as those across the Parkes beam $\tau_1$. 
The absence of detectable OH absorption toward the pulsar allows us to place an upper limit on  $\tau_1$. 
The $1\sigma$ noise of the optical-depth profile observed at the 1667 MHz transition is $\tau^{\rm OH}_{\rm rms}=0.0041$. 
Since the gas is local, all the continuum background emission ($T_{\rm bg}=$16.5 K) lies behind it. 
Based on Equation \ref{eq:rt_OH_off}, the excitation temperature must satisfy 
\begin{equation}
 T_{\rm ex}^{\rm OH} \gtrsim \frac{T_\mathrm{\rm b}^\mathrm{OFF} (\rm OH)}{3\tau^{\rm OH}_{\rm rms}}+T_{\rm bg}, 
\label{eq:tex_dwg}
\end{equation}
where $T_\mathrm{\rm b}^\mathrm{OFF} (\rm OH)=$ $\sim$0.04 K represents the peak OH emission during pulsar-off after continuum subtraction across $-20$ to $4$ \kms\ for both transitions. 
This yields $T_{\rm ex}^{\rm OH} \gtrsim 19.8$ K, which is higher than the typical values measured for the main-line transitions in diffuse gas, but still within the range measured in previous studies \citep[e.g.,][]{2018ApJS..235....1L, 2018ApJ...862...49N,2023PASA...40...15H}.

Evidence for two phases of OH-bearing gas has been reported in the Milky Way: a cold, dense phase detectable in both absorption and emission, and a warm, diffuse phase that appears only in OH emission, coinciding with the deepest \hi\ absorption features and warm \hi\ emission ($\sim100$ K) but lacking CO emission and OH absorption \citep{1996A&A...314..917L}.
\citet{1996A&A...314..917L} attributed the latter to chemical processes in the denser portions of the interstellar atomic gas.
The peak \hi\ optical depth toward PSR~J1644$-$4559 from \citet{2025ApJS..278...13L} in the local velocity range ($-20$ to 4 \kms) spans 0.3--1.1, with corresponding warm \hi\ emission brightness temperatures of $\sim80$--100 K.
Unlike the CO-dark OH emission at local velocities reported by \citet{1996A&A...314..917L}, the OH features detected in the pulsar-off spectra but absent in the pulsar absorption spectra have corresponding $^{12}$CO emission in the convolved Mopra spectrum, as shown in Figure~\ref{fig:blrm_tau_blrm_psroff}.
This suggests that these local OH emission features are more likely associated with relatively warm molecular gas traced by CO rather than a CO-dark phase in predominantly atomic gas.
If this OH emission originates from gas in front of the pulsar, it would imply the presence of warm molecular gas with high OH excitation temperatures of $\gtrsim 19.8$ K in the local Galaxy.

\paragraph{Scenario II: Subbeam spatial structure} 

The Parkes beam at 1666 MHz has a FWHM of 12.4\arcmin, while the effective angular size of the pulsar continuum emission is $\sim$0\arcsec.03 based on temporal broadening measurements of pulses due to interstellar scattering \citep{2005AJ....129.1993M}.
If the OH gas is clumpy and does not intercept the pulsar sight line, emission can be detected in the beam-averaged pulsar-off spectrum without producing absorption against the pulsar, regardless of the intrinsic optical depth or excitation temperature of the gas.
In this case, the observed OH emission is beam-diluted, implying that the measured brightness temperature and OH column density inferred from the beam-averaged emission spectra represent lower limits to the intrinsic values for OH clumps.

\subsubsection{Detection of CO-dark OH Emission in Outer Galaxy}
\label{sec:outer_gal}

At velocities between $4$ and $\sim30$ \kms, corresponding to the outer-Galaxy gas with an unambiguous far-side kinematic distance solution \citep{2025ApJS..278...13L} and inferred $R_{\rm gal}$ ranging from $\sim$9.0 to 13.8 kpc, weak emission features with peak brightness temperatures of $\lesssim$25 mK are detected in both OH main lines. 
For the 1665 MHz transition, the emission contains a very broad component that further extends to $\sim65$ \kms. 
The detection of the intrinsically weaker 1665 MHz transition without corresponding 1667 MHz emission can arise from small differences in the excitation temperatures of the main lines, with the 1665 MHz line more commonly the higher of the two \citep[e.g.][]{1979ApJ...234..881C, 2018ApJ...858...57E, 2018ApJS..235....1L}. In such cases, it is possible that only the 1665 MHz line has sufficient contrast against the background continuum to be detectable. That said, the broad extent of our 1665 MHz signal raises suspicions of residual uncorrected baseline structure. To assess this, we applied polynomial and Fourier-series fits of increasing order up to 10 as described in Section~\ref{sec:baseline_off} and Appendix~\ref{sec:blrm_comp}. 
We find that the feature remains in both polarizations for orders up to 10. Inspecting the optimal baseline solutions visually (see Figure \ref{fig:psroff_blrm_comp_mainline}), we see that, on one hand, the broad emission sits atop a prominent ``hump'' in the baseline fit for the YY polarization, suggesting that a small manual adjustment in the baseline solution might remove it almost completely. On the other hand, this is not true for the XX spectrum, which has a much stiffer fit over this part of the band and yet still shows the broad emission signal.
Although these factors suggest that the broad component of the 1665 MHz emission is unlikely to be purely an artifact of the baseline model, we cannot exclude the possibility. We therefore classify this component as a tentative detection that requires independent confirmation with a different telescope system.

Restricting ourselves only to places where emission is detected in both transitions, we clearly see faint features between $\sim$10 and 30 \kms\ without corresponding $^{12}$CO emission but coincident with \hi\ emission, as shown in Figure~\ref{fig:blrm_tau_blrm_psroff}. This is very similar to the CO-dark diffuse OH emission reported by \citet{2021ApJ...914...72B} in the outer Galaxy.
These detections support the presence of molecular gas extending beyond the regions traced by CO surveys in the outer Galaxy and represent a rare additional example of such CO-dark OH emission.

We estimate the corresponding CO-dark OH column density using the 1667 MHz transition, which both excludes the suspect broad component and is less affected by RFI.
Assuming the OH gas fills the Parkes beam and is optically thin ($\tau_1 \ll 1$), we use
\begin{equation}
    N(\rm OH) = C_0\, \frac{T_{\rm ex}}{T_{\rm ex}-T_{\rm bg}} \int^{v_{\mathrm{ up}}}_{v_{\mathrm{low}}}T_{\rm b} (v)\, dv,
    \label{eq:NOH_outer_gal}
\end{equation}
where $v_{\rm low}=10$ \kms\ and $v_{\rm up}=30$ \kms\ define the velocity interval over which OH emission is detected in the 1667 MHz pulsar-off spectrum.
Although the maximum background continuum emission within the Parkes beam along this line of sight is $\sim16.5$ K, the contributions from Galactic synchrotron radiation and \hii\ regions are expected to be mainly concentrated toward the inner Galaxy. 
For the outer-Galaxy gas considered here, the background continuum is likely dominated by the CMB. 
We thus adopt $T_{\rm bg}=4$ K and $T_{\rm ex}=$5.1 K, following \citet{2021ApJ...914...72B}.
This gives the OH column density of 1.5$\times10^{14}$ cm$^{-2}$, which is of the same order of magnitude as the value $7.4\times10^{14}$ cm$^{-2}$ estimated by \citet{2021ApJ...914...72B} for the CO-dark diffuse OH emission detected in the outer Galaxy in the second quadrant. 
Assuming an OH-to-H$_2$ abundance ratio $X_{\rm OH} \equiv N({\rm OH})/N({\rm H}_2) \sim 10^{-7}$ \citep{2018ApJ...862...49N}, the corresponding H$_2$ column density is $N(\rm H_2)\sim$1.5$\times10^{21}$ cm$^{-2}$.

\subsection{New OH Absorption Components and Their Properties Toward PSR~J1644$-$4559}
\label{sec:new_abs_detections}

\citet{2005Sci...309..106W} detected OH main-line absorption toward PSR~J1644$-$4559 at only two discrete velocities, $\sim -44$ and $-32$ \kms, limited by their integration time and velocity resolution ($\sim$0.7 \kms). 
Our observations, with an rms optical-depth noise of $\sigma_\tau = 0.0041$ at a velocity resolution of 0.088 \kms, reveal continuous OH absorption spanning $-54$ to $-28$ \kms\ resolved into 13 Gaussian components, as listed in Table~\ref{tab:gauss}.
This represents a significant increase in the number of detected features along this sight line and demonstrates that the two features reported by \citet{2005Sci...309..106W} are composites of multiple narrower components.

\subsubsection{OH Optical Depths and Column Densities}
\label{sec:tau_NOH}

The two features previously identified by \citet{2005Sci...309..106W} at $\sim$$-44$ and $-32$ \kms\ are resolved into four and three components in our spectra, respectively, in both OH main-line transitions. 
These components exhibit peak optical depths of $\tau_0 \sim 0.02$--0.1 at 1667 MHz and $\sim$0.01--0.1 at 1665 MHz, with most showing $\tau_0 \sim 0.1$ at 1667 MHz, comparable to values typically observed along sight lines through the Galactic plane \citep{2018A&A...618A.159R, 2023PASA...40...15H, 2025A&A...700A.171R, 2026ApJ...996...15C}. 
The derived OH column densities span $N({\rm OH})_{\rm mean} = (0.2$--$1.9) \times 10^{14}$ cm$^{-2}$ (assuming $T_{\rm ex} = 3.4$ K) to $N({\rm OH})$ = 
(1.0--7.9)
$\times 10^{14}$ cm$^{-2}$ (assuming all background continuum lies behind the OH gas), from the 1665 and 1667 MHz transitions. 
Adopting an OH-to-H$_2$ abundance ratio of $X_{\rm OH} \equiv N({\rm OH})/N({\rm H}_2) \sim 10^{-7}$ \citep{2018ApJ...862...49N}, these values correspond to molecular hydrogen column densities of $N({\rm H}_2) = (0.2$--1.9) $\times 10^{21}$ cm$^{-2}$ to  
(1.0--7.9)$\times 10^{21}$ cm$^{-2}$.

The six newly detected components, by contrast, exhibit significantly lower peak optical depths of $\tau_0 \sim 0.010$--0.028 at 1667 MHz and $\sim$0.008--0.015 at 1665 MHz, which are more characteristic of the diffuse OH gas previously detected at higher Galactic latitudes \citep{2018ApJS..235....1L, 2023PASA...40...15H}.
Recently, \citet{2026ApJ...996...15C} detected comparably low OH optical depths, reaching $\sim$0.01, in the Galactic plane from sensitive interferometric observations with the Very Large Array (VLA).
In addition to high-sensitivity, accurate measurements of such low optical depths benefit from observing techniques that minimize contamination from extended line emission and systematic uncertainties associated with reference spectra. 
Pulsars with extremely small angular size together with their on- and off-pulse states within each pulse period, provide precise optical-depth profile measurements without moving the telescope to obtain a separate off-source reference spectrum.
Similarly, interferometric observations can spatially filter smooth extended line emission while retaining absorption against bright continuum point sources. 
The estimated OH column densities range from $N({\rm OH})$ = (0.06--0.31)$ \times 10^{14}$ cm$^{-2}$ to (0.2--1.6) 
$\times 10^{14}$ cm$^{-2}$, corresponding to molecular hydrogen column densities of $N({\rm H}_2)$ = (0.6--3.1) $\times 10^{20}$ cm$^{-2}$ (assuming $T_{\rm ex} = 3.4$ K) to (0.2--1.6)   
$\times 10^{21}$ cm$^{-2}$ (assuming all background continuum lies behind the OH gas).
The lowest value in this range,$N({\rm H}_2) \sim 6\times10^{19}$ cm$^{-2}$, is obtained for the component at $\sim-53.2$ \kms\ under the assumption of $T_{\rm ex}=3.4$ K.
This value corresponds to an effective Galactic synchrotron background contribution of only $\sim0.7$ K above the CMB.
Given that the pulsar lies at a distance of $\sim4.1$ kpc, corresponding to an LSR velocity of $\sim-65$ \kms\ \citep{2025ApJS..278...13L}, it is unlikely that such a small fraction of the Galactic synchrotron continuum along this sight line lies behind the $\sim-53.2$ \kms\ component.
Although the relevant background temperature behind this component is expected to be lower than the maximum beam-averaged continuum brightness temperature of 16.5 K, it is likely higher than the value implied by the $T_{\rm ex}=3.4$ K assumption.
This would suggest a higher $T_{\rm ex}$, and hence higher $N({\rm OH}$) and $N({\rm H_2}$).
The lower end of the inferred column density range should thus be regarded as a lower limit rather than a realistic estimate.

All 13 detected OH optical-depth components in the inner Galaxy have corresponding $^{12}$CO($J=1{-}0$) emission counterparts present in the Mopra Southern Galactic Plane CO Survey when convolved to match the Parkes beam, 
as shown in the bottom panel of Figure~\ref{fig:blrm_tau_blrm_psroff}.
This is consistent with previous studies reporting a lack of detections for CO-dark molecular gas traced by OH main-line absorption or emission in the Galactic plane \citep{2014MNRAS.439.1596D,2025A&A...700A.171R}.
We note that this CO emission is measured over a much larger beam than the pulsar pencil beam ($\sim$0\arcsec.03). 
At the native $0.6'$ resolution of the Mopra data, as illustrated in the bottom panel of Figure~\ref{fig:tau_OH_CO}, the farthest OH components (1 and 2 at $\sim -53$ \kms) do not exhibit clear $^{12}$CO counterparts.
This apparent nondetection may be due to the limited sensitivity of the Mopra survey.

The coexistence of high- and low-optical-depth OH components along a single pencil-beam sight line through the inner Galactic plane indicates that low-column-density OH-bearing gas, previously observed primarily at higher latitudes, also pervades the disk.
While 11 out of 13 OH components are CO-bright, the two weak components at $\sim-53$ \kms\ lack clear CO counterparts at the native Mopra resolution, raising the possibility that part of the low-optical-depth OH gas in the plane is CO-dark.
Confirming this requires deeper CO observations at matched angular resolution ($\sim0$\arcsec.03).
Nevertheless, the detection of these faint OH components requires high-sensitivity absorption measurements to fully characterize the OH-bearing molecular gas in the Galactic disk.

\subsubsection{Main-line Excitation Properties}
\label{sec:excitation}

\begin{figure}
\centering
\includegraphics[width=0.86\linewidth]{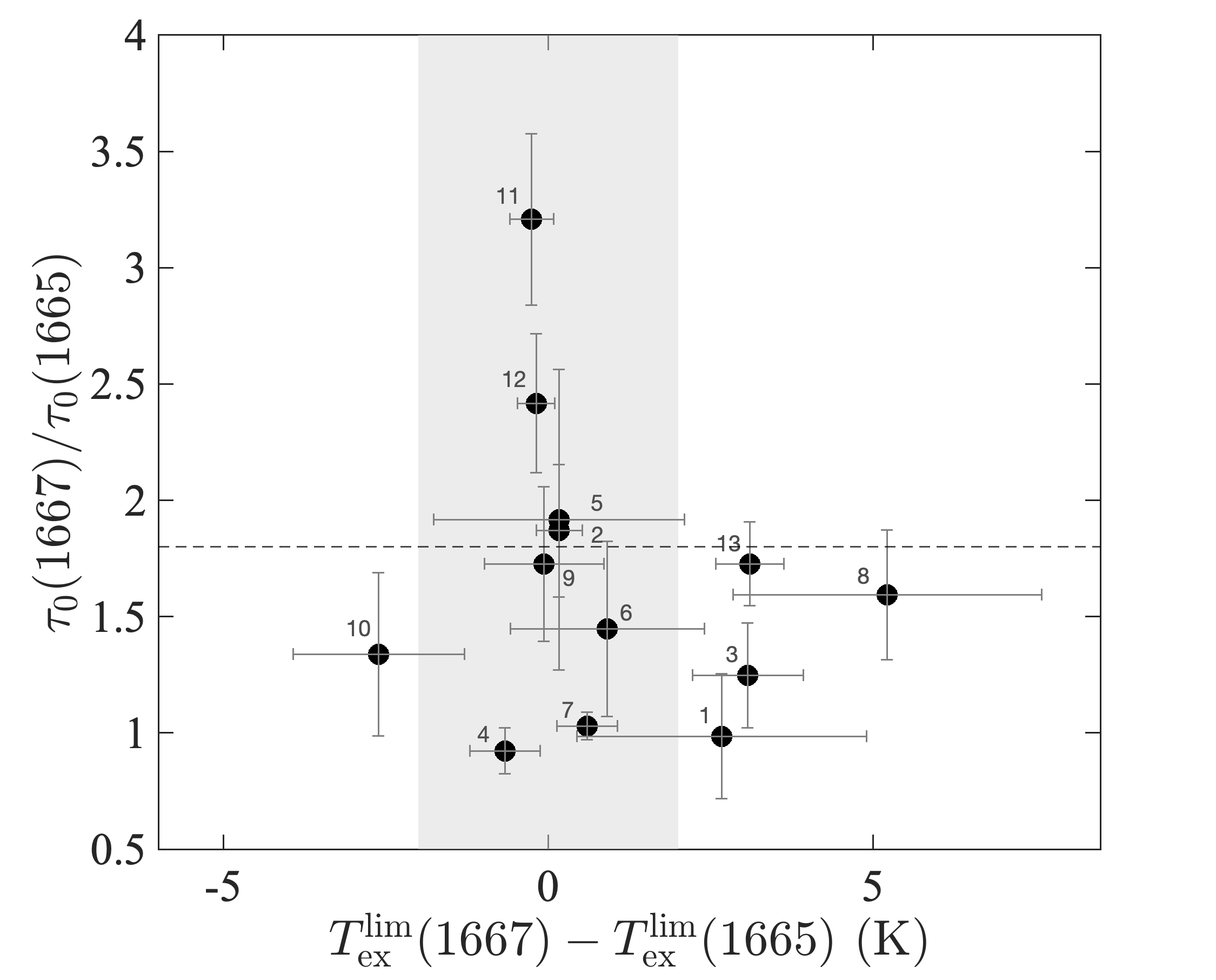}
\includegraphics[width=0.86\linewidth]{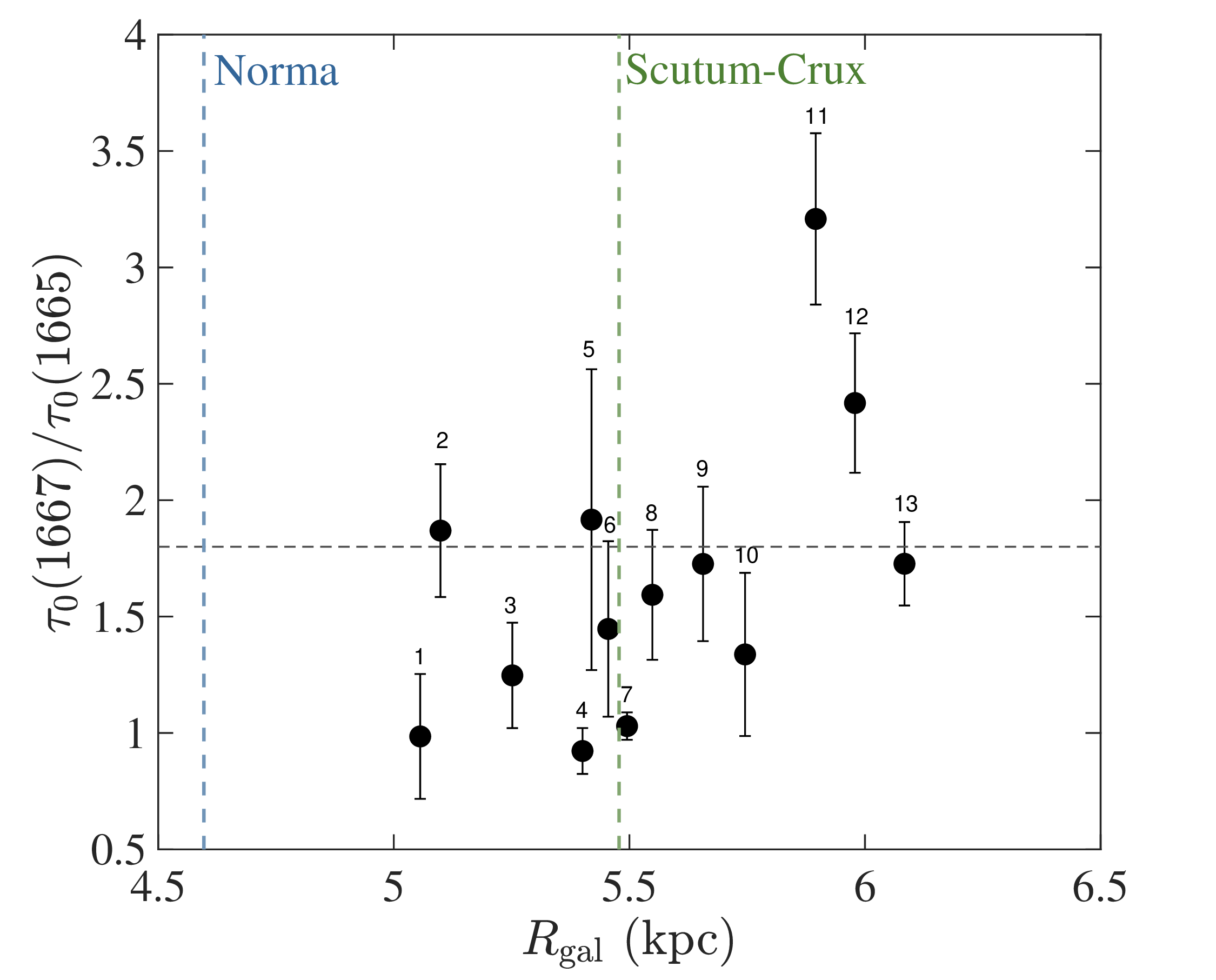}
\caption{\textit{Top}: peak optical-depth ratio between the 1667 and 1665 MHz transitions, $\tau_{0}(\rm 1667)/\tau_{0}(\rm 1665)$, as a function of the excitation temperature difference, $T_{\rm ex}^{\rm lim}(1667) - T_{\rm ex}^{\rm lim}(1665)$. The gray shade region indicates $|T_{\rm ex}^{\rm lim}(1667) - T_{\rm ex}^{\rm lim}(1665)|<2$ K. The horizontal dashed line represents the LTE optical-depth ratio, $\tau_0^{\rm 1667}/\tau_0^{\rm 1665}=1.8$. 
Error bars represent $\pm1\sigma$ uncertainties. 
\textit{Bottom}: peak optical-depth ratio between the 1667 and 1665 MHz transitions, $\tau_{0}(\rm 1667)/\tau_{0}(\rm 1665)$, as a function of Galactocentric distance, $R_{\rm gal}$ derived using Equation~\ref{e:Rgal} \citep{2013A&A...554A.103P}. Error bars denote $\pm1\sigma$ uncertainties propagated from the Gaussian decomposition. 
The blue and green dashed lines mark the locations of the Norma and Scutum-Crux spiral arms, respectively, based on the parameters from \citet{2026arXiv260211838O}. 
The numbers label the Gaussian component indices listed in Table~\ref{tab:gauss}.} 
\vspace{0.2cm}
\label{fig:tau0_tex_rgal_tau} 
\end{figure}

The relationships between the main-line peak optical depths and excitation temperatures are shown in the top panel of Figure~\ref{fig:tau0_tex_rgal_tau}. 
Under LTE conditions, the excitation temperatures of the 1665 and 1667 MHz transitions are equal, with the expected optical depth ratio $\tau_0(1667)/\tau_0(1665)$ of 1.8.
We find that only $\sim$46\% of components exhibit $\tau_0(1667)/\tau_0(1665)$ of 1.8 within the 1$\sigma$ uncertainties propagated from the Gaussian decomposition, indicating that departures from LTE are common along this sight line.
Such main-line anomalies are commonly attributed to non-LTE excitation driven by far-infrared radiation fields (e.g., warm dust) or collisional pumping associated with shocks and flows \citep[e.g.][]{1977ApJ...216..308C,1979ApJ...234..881C,2014MNRAS.439.1596D,2023PASA...40...15H}.
The estimated excitation temperatures $T_{\rm ex}^{\rm lim}$ (assuming all the background continuum lies behind the OH gas) have a median difference of $\sim$0.2 K, and $\sim$77\% of the components exhibit excitation differences within $\pm$2 K within 1$\sigma$ uncertainty, consistent with previously reported anomalous excitation in the OH main lines in the diffuse ISM \citep[e.g.][]{1977ApJ...216..308C,1979ApJ...234..881C,2014MNRAS.439.1596D,2018ApJS..235....1L,2018ApJ...858...57E,2023PASA...40...15H}. 
Previous studies have reported that the 1665 MHz transition tends to exhibit a higher excitation temperature than the 1667 MHz line \citep{1977ApJ...216..308C,1979ApJ...234..881C,2018ApJ...858...57E,2018ApJS..235....1L}.
In contrast, our measurements show no clear evidence for such a tendency.
Instead, for components with $|T_{\rm ex}^{\rm lim}(1667)-T_{\rm ex}^{\rm lim}(1665)|>2$ K, the 1667 MHz transition has the higher excitation temperature.

The bottom panel of Figure~\ref{fig:tau0_tex_rgal_tau} presents the peak optical depths of the OH main lines as a function of Galactocentric radius, $R_{\rm gal}$, derived from Equation~\ref{e:Rgal}. 
The ratio $\tau_0(1667)/\tau_0(1665)$ decreases systematically toward smaller Galactocentric radii, with several components exhibiting values $< 1.8$, and in some cases approaching or falling below unity, with uncertainties larger than 1.5$\sigma$. 
This trend indicates an enhancement of the 1665 MHz transition relative to the 1667 MHz toward the inner Galaxy along this sight line. 
A similar enhancement of the 1665 MHz optical depth in the inner Galaxy, relative to outer Galaxy and off-plane sight lines, was reported by \citet{2023PASA...40...15H}. 
However, this study was not able to determine whether the effect was truly intrinsic, as their inner-Galaxy optical depths were derived using a different observational technique than the rest of their sample. They also did not explore potential trends with the Galactocentric radius. 
Our observations probe a single sight line with 13 components spanning a limited Galactocentric range ($\sim 5.0$--6.2 kpc).
A larger sample of resolved OH absorption measurements toward pulsars across diverse Galactic environments is required to establish the robustness and physical origin of the observed trend with $R_{\rm gal}$.

\subsection{Observational Evidence for Pencil-Beam Effects in OH Line Profile Measurements and Implications}  
\label{sec:pencilbeam}

\subsubsection{Evidence for Subbeam OH Structures}
Previous OH absorption studies toward pulsars (PSR~B1849+00 and B1718$-$35) have found that line widths measured against pulsars are generally narrower than those measured against spatially extended background sources located in front of the pulsar, such as supernova remnants, in pulsar-off observations at 1665 and 1667 MHz \citep{2003ApJ...592..953S, 2008ApJ...677..373M}.
Two scenarios have been proposed to explain these observations: 
(1) both measurements probe the same OH component, whose angular size exceeds that of the pulsar but is smaller than the telescope beam, therefore presenting narrower line widths, or
(2) the pulsar line of sight intersects additional OH gas that is not sampled against the extended background continuum.

For our present source, PSR~J1644$-$4559 (B1641$-$45), \citet{2005Sci...309..106W} reported narrower line widths at 1612 and 1720 MHz, but comparable in the main-line absorption profiles toward the pulsar and against the \hii\ region G339.109$-$00.233 located beyond the pulsar.
They interpreted the narrower 1612 and 1720 MHz features toward the pulsar as evidence that the pulsar pencil beam intersects small, dense OH cloudlets whose spectral signatures are diluted in the beam-averaged  spectra against the extended \hii\ region, thereby favoring the first scenario.

However, the first scenario alone does not explain the comparable main-line line widths reported by \citet{2005Sci...309..106W}, unless the main-line absorption toward the pulsar consists of narrower components that remained unresolved in their observations.
The limited velocity resolution ($\sim 0.7$ \kms) and sensitivity of the earlier study were insufficient to decompose the main-line absorption into such narrow components, preventing a definitive distinction between the two scenarios based on the satellite lines alone.

Our observations resolve this ambiguity for the first time for the component at $\sim-43$ \kms, due to substantially improved velocity resolution of $\sim0.088$ \kms. 
In the pulsar-off spectra, the \hii\ region G339.109$-$00.233, located at $\sim-120$ \kms\ identified by its radio recombination line (RRL; \citealt{1987A&A...171..261C,2014ApJS..212....1A}), serves as the background source, producing a single Gaussian feature near $\sim-43$ \kms\ with a line wdith of $\sim$3.5 \kms\ generated by the intervening OH cloud. 
In contrast, over the same velocity range, the pulsar optical-depth spectra resolved this feature into four narrower distinct components (components 4--7 listed in Table~\ref{tab:gauss}) with individual line widths of 0.4--1.8 \kms. 
It demonstrates that the broad pulsar-off feature does not necessarily represent a single kinematic structure, but rather the blend of multiple subcomponents with different centroid velocities observed against the extended background source.

These results strongly support the first scenario for this cloud and provide additional observational support for the interpretation of   \citet{2005Sci...309..106W}, indicating that the OH-bearing gas exhibits clumpy subbeam structures at least for this cloud. 
Multiple discrete OH components are present within the Parkes beam, each individually resolved by the pulsar pencil beam ($\lesssim$0\arcsec.03), but blended into a single broad feature when observed against the extended \hii\ region. 
Our observations, therefore, provide direct evidence that the statistics of OH absorption depend on the angular size of the background source, and explicitly demonstrate how spatial averaging blends multiple narrow components into a single Gaussian profile.

\subsubsection{Comparison of OH Optical-depth Line Widths with Interferometric Studies}

We compared the line widths of our OH components measured against the pulsar with those reported using interferometers in the Galactic plane.
\citet{2018A&A...618A.159R} measured OH 1665 and 1667 MHz optical depths with VLA at a spatial resolution of $\sim$20\arcsec\ and a velocity resolution of 1.5 \kms\ toward continuum sources in the Galactic plane, 90\% of which are associated with \hii\ regions, finding line widths of 2.5--11.8 \kms\ with a median of $\sim$3.7 \kms.
\citet{2023PASA...40...15H} obtained OH 1665 and 1667 MHz optical depths toward both extended \hii\ regions and compact extragalactic sources at 0.09 \kms\ velocity resolution with the Australia Telescope Compact Array (ATCA) and the telescope beam of $\sim30$\arcsec\ in the Galactic plane.
Their ATCA samples have line widths (excluding maser features identified by their strongly anomalous main-line ratios, with some cases exhibiting negative optical depth) of 1.5--8.5 \kms.
Only five components were detected toward two extragalactic sources, G347.75$-$1.14 and G356.91+0.08, which serve as point-like background sources.
However, the single detected component toward G347.75$-$1.14 is poorly constrained, with $\Delta v = 1.54^{+0.53}_{-1.32}$ \kms. 
For G356.91+0.08, two of the four fitted components, with $\Delta v = 5.8^{+1.78}_{-0.76}$ and $2.23^{+0.57}_{-2.00}$ \kms, are highly uncertain because of the large spectral noise, leaving only two reasonably constrained components with $\Delta v = 2.44^{+0.25}_{-0.25}$ and $2.83^{+0.34}_{-0.28}$ \kms, insufficient for a meaningful comparison with the samples against extended \hii\ regions.
We therefore compare our results only with the line widths obtained against the extended \hii\ regions in \citet{2023PASA...40...15H}, which has line widths of 1.7--8.5 \kms\ and a median of 3.9 \kms.
By contrast, the OH optical-depth components detected toward PSR~J1644$-$4559 span $0.4$--$3.7$ \kms, with a median line width of $\sim$1.2 \kms. 
Although the samples are not identical and likely probe different environments, the systematically narrower line widths measured toward the pulsar suggest that component blending remains a concern even for interferometric OH absorption studies toward extended \hii\ regions in the Galactic plane at several tens of arcseconds. 

\subsubsection{Implications for Turbulent Velocity Dispersion and Two-phase ISM Model}

The two-phase ISM model predicts that shock-compressed warm neutral medium (WNM) fragments into small (less than thousands of astronomical units) cold cloudlets through thermal instability \citep[e.g.][]{2002ApJ...564L..97K,2005A&A...433....1A,2007A&A...465..431H}.
In this picture, the relative motion among cloudlets can reach several \kms, being supersonic with respect to the CNM sound speed but subsonic relative to the surrounding WNM, while the internal velocity dispersion of each cloudlet is generally subsonic with respect to the CNM \citep{2005ApJ...633L.113H}.
If molecular gas forms within such cold CNM cloudlets, its kinematics may inherit this hierarchical structure.
This scenario has been supported observationally.
\citet{2012ApJ...754...95T} detected CO cloudlets on scales of $\sim$1000--10000 au with narrow internal line widths ($\sim0.6$ \kms), implying small nonthermal broadening.
The cloudlets exhibit a relative velocity scatter of 1--2 \kms, which is supersonic with respect to typical CNM but subsonic relative to the WNM.
A recent \hi\ study identified thousands of subparsec-scale CNM clumps whose mass spectrum at intermediate mass resembles that of CO clumps, suggesting that molecular clouds may inherit the hierarchical structure of the CNM \citep{2026PASJ..tmp..214M}.

Assuming that nonthermal line broadening is dominated by turbulence, the one-dimensional turbulent velocity for OH gas is calculated as
\begin{equation}
\label{eq:v_tur}
v_{\rm tur, 1D}=\sqrt{(\Delta v_0/2.355)^2- kT_{\rm kin}/m_{\rm OH},}
\end{equation}
where $\Delta v_0$ is the FWHM line width presented in Table~\ref{tab:gauss}, $m_{\rm OH}=17m_{\rm H}$ is the mass of the OH molecule, and $k$ represents Boltzmann's constant.
For the OH feature at $\sim-43$ \kms, our high-sensitivity and high-velocity resolution optical-depth spectra along the pulsar pencil beam resolve the feature into four narrow components.
Averaging the FWHM line widths measured independently at 1665 and 1667 MHz gives $\Delta v_0^{\rm average}\sim$ 1.77, 0.46, 0.66, and 0.64 \kms\ for components 4--7, respectively. 
The narrowest component ($\Delta v_0^{\rm average}=$ 0.46 \kms) places an upper limit of $T_{\rm kin}<$ 79 K if its line width is assumed to be entirely thermal.
Assuming $T_{\rm kin}=$10 and 75 K, the resulting $v_{\rm tur, 1D}$ for the four components are  $\sim$0.75, 0.18, 0.27, and 0.26 \kms, and $\sim$0.72, 0.05, 0.21, and 0.19 \kms, respectively.
The corresponding three-dimensional turbulent velocity ($v_{\rm turb, 3D} = \sqrt{3}\,v_{\rm turb, 1D}$; \citealt{2003ApJS..145..329H})
are 1.29, 0.32, 0.47, and 0.46 \kms\ for $T_{\rm kin}=10$ K, and 1.26, 0.09, 0.36, and 0.34 \kms\ for $T_{\rm kin}=75$ K.

All of these OH optical-depth components are associated with CNM features traced by corresponding \hi\ absorption \citep{2025ApJS..278...13L}.
If the OH gas forms in small CNM cloudlets and inherits their motions, its turbulent motions can be compared with the CNM sound speed. 
Following the method described in \citet{2003ApJS..145..329H} and adopting a representative CNM spin temperature of $T_{\rm s}=50$ K, the sound speed of CNM is
$C_{\rm s}=\sqrt{kT_{\rm s}/(1.4m_{\rm H})}\sim0.54$ \kms. 
The turbulent Mach number ($M_{\rm t}=v_{\rm tur,3D}/C_{\rm s}$) for four OH components are 2.40, 0.59, 0.88, and 0.84 for $T_{\rm kin}=10$ K, and 2.33, 0.17, 0.67, and 0.63 for $T_{\rm kin}=75$ K, respectively. 
Thus, the broadest component is mildly supersonic, while the remaining three components have subsonic internal turbulent velocities.

The same velocity interval was unresolved toward the extended \hii\ region in the pulsar-off spectra and in the earlier pulsar optical-depth spectra due to limited velocity resolution and sensitivity \citep{2005Sci...309..106W}, appearing as a broad feature with $\Delta v_0\simeq3.5$ \kms .
Interpreting this unresolved feature as a single cloud would give $v_{\rm tur, 1D}\simeq1.47$ \kms, overestimating the internal one-dimensional turbulent velocity by a factor of $\sim2$--29 relative to the individual resolved components and implying highly supersonic turbulence.

Our results suggest that the molecular gas at $\sim-43$ \kms\ comprises multiple discrete narrow components with small internal turbulent velocities, ranging from subsonic to mildly supersonic relative to the typical sound speed in CNM.
The velocity scattering among components, $\sim$3.5 \kms, far exceeds the internal line width of individual components, reflecting bulk motions among clouds rather than the internal highly supersonic turbulent velocity within a single coherent structure.
Although the spatial scales of the individual OH components are unconstrained, the detection of narrow-line-width OH clouds whose collective motion mimics supersonic turbulence when unresolved is consistent with the two-phase ISM picture.
Pulsar phase-resolved spectroscopy, by probing an effectively pencil-beam line of sight, therefore reveals intrinsic spectral-line structures and enables more accurate characterization of OH kinematics.

\section{Conclusion} 
\label{sec:concl}

We present the first high-sensitivity, high-velocity-resolution OH main-line observations at 1665 and 1667 MHz toward a pulsar, PSR~J1644$-4559$, with the Parkes UWL over $\sim$71.6 hr of integration.  
The pulsar phase-resolved spectra mode on the Parkes UWL enables simultaneous high-velocity resolution ($\sim0.088$ \kms) measurements of OH optical-depth spectra against the pulsar, with an rms noise $\sigma_\tau$ of $\sim$0.004, and deep pulsar-off OH spectra within the Parkes beam, with an rms noise $\sigma_\mathrm{T_{b}}$ of $\sim$3.0 mK, thereby probing the molecular ISM both along the pulsar pencil beam and, through the pulsar-off spectra, across the Parkes beam from the inner to the outer Galaxy along a single fourth-quadrant sight line.
Our main results are as follows. 

\noindent{From the deep pulsar-off OH emission spectra:}
 
\begin{itemize}

\item No pervasive, broad OH emission is detected in the inner Galaxy ($R_{\rm gal} \approx 3.0$--$4.8$ kpc) down to a $3\sigma$ brightness temperature limit of $\sim$3 mK at a velocity resolution of $0.088$ \kms.

\item At local velocities ($-20$ to $+4$ \kms), we detect OH emission features with corresponding $^{12}$CO counterparts but no associated OH absorption against the pulsar.
Given the high continuum background ($T_{\rm bg} \approx 16.5$ K) across the Parkes beam, this indicates either the existence of warm OH gas with $T_{\rm ex}^{\rm OH} \gtrsim 19.8$ K or clumpy OH gas that does not intersect the pulsar line of sight, independent of the gas excitation conditions.

\item At outer-Galaxy velocities ($4$ to $30$ \kms), we detect broad OH emission in both main lines spanning $10$ to $30$ \kms\ (peak SNR $\sim$8) without corresponding $^{12}$CO emission, indicative of CO-dark molecular gas. 
The morphology resembles the thick-disk CO-dark diffuse molecular gas reported by \citet{2021ApJ...914...72B}.
The inferred H$_2$ column density is 1.5$\times10^{21}$ cm$^{-2}$ based on the 1667 MHz spectrum, presenting a rare additional example of such CO-dark OH emission in the outer Galaxy.
\end{itemize}

\noindent From the OH optical-depth spectra toward the pulsar:   

\begin{itemize}
 
\item We identify 13 OH absorption components spanning $-54$ to $-28$ \kms. 
The two features previously reported by \citet{2005Sci...309..106W} are resolved into seven narrower components, demonstrating that the earlier detections were blends of multiple substructures.
Our improved sensitivity reveals six additional components. 
The seven components associated with the previously known features have peak optical depths of $\tau_0 \sim$0.01--0.1, comparable to those commonly observed along Galactic plane sight lines, with inferred OH column densities of $(\sim0.2$--$7.9) \times 10^{14}$ cm$^{-2}$.
The six newly detected components exhibit significantly lower peak optical depths, $\tau_0 \sim$ 0.008--0.028, characteristic of more diffuse OH gas typically detected at higher Galactic latitudes, with inferred column densities of (0.06--1.6)$\times 10^{14}$ cm$^{-2}$, such faint components are detectable only through high-sensitivity and high-resolution observations via pulsar or interferometric observations.

\item Departures from LTE are common in the OH gas along this sight line. 
54\% of the components show $\tau_0(1667)/\tau_0(1665)$ deviating from the LTE value of 1.8, while 77\% exhibit main-line excitation temperature differences within $\pm$2 K, consistent with the anomalous excitation commonly observed in OH in molecular clouds. 
For the components with 
$|T_{\rm ex}^{\lim}(1667)-T_{\rm ex}^{\lim}(1665)|>2$, the 1667 MHz transition tends to exhibit the higher excitation temperature.
$\tau_0(1667)/\tau_0(1665)$ decreases toward smaller Galactocentric radii, with several components approaching or falling below unity, suggesting enhanced non-LTE excitation in the inner Galaxy.

\item At $\sim$$-43$ \kms, the pulsar optical-depth spectrum resolves four distinct components (FWHM 0.4--1.8 \kms) whereas the pulsar-off spectrum against the \hii\ region G339.109$-$00.233 shows only a single broad feature (FWHM $\sim$3.5 \kms), providing direct evidence for clumpy subbeam structure in the OH-bearing gas.
The resolved line widths across all 13 components range from 0.4 to 3.7 \kms\ with a median of 1.2 \kms, systematically narrower than those measured with the interferometers toward resolved extended continuum sources, indicating that component blending remains significant even at tens of arcsecond resolution.

\item The resolved OH optical-depth components near $-43$ \kms\ exhibit subsonic to mildly supersonic internal motions relative to the typical CNM sound speed, while the velocity scatter among components ($\sim$3.5 \kms) far exceeds the internal line width of any individual component.
Treating the broad, unresolved OH component, observed toward the extended \hii\ region emission in the pulsar-off spectra and previously detected by \citet{2005Sci...309..106W}, as a single component would overestimate the one-dimensional internal turbulent velocity by a factor of $\sim$2--29.
This broad component reflects intercloud bulk motions rather than highly supersonic internal turbulence within a single coherent cloud, consistent with the two-phase ISM model in which molecular structures form within CNM condensations and inherit their hierarchical kinematics.

\end{itemize}

\begin{acknowledgments}
This work is supported by the National Natural Science Foundation of China (NSFC) program Nos.\ 12588202, 12203044, and 12373026, by the Leading Innovation and Entrepreneurship Team of Zhejiang Province of China grant No.\ 2023R01008, by the National Key R\&D program of China grant No.\ 2025YFE0108200.
D.L. is a new Cornerstone investigator.
Murriyang, CSIRO's Parkes radio telescope, is part of the Australia Telescope National Facility (https://ror.org/05qajvd42) which is funded by the Australian Government for operation as a National Facility managed by CSIRO. We acknowledge the Wiradjuri people as the Traditional Owners of the Observatory site.
We thank Lawrence Toomey, Andrew Jameson, Willem van Straten, James A. Green, and Stacy Mader for their assistance with the observations and data processing. 
We are also grateful to Carl Heiles for providing the IDL code for Doppler corrections.

\end{acknowledgments}

\appendix
\renewcommand{\thefigure}{\thesection.\arabic{figure}}
\setcounter{figure}{0}
\renewcommand{\thetable}{\thesection.\arabic{table}}
\setcounter{table}{0}

\section{Best-fit Results of Pulsar Continuum Models}
\label{sec:blrm_Tpsr}
For each of the 19 observing epochs ($i=1,\ldots,19$), the continuum $T^{(i)}_\mathrm{psr}$ was modeled by fitting a first-order polynomial $T^{(i)}_\mathrm{psr} (v)= a^{(i)}+b^{(i)} v$.
The best-fit values of $a$ and $b$ for the 1665 and 1667 MHz transitions across each of the 19 epochs are listed in Table~\ref{tab:Tpsr_ab}.
The observing dates and times for each epoch are provided in \citet{2025ApJS..278...13L}. 
\begin{deluxetable*}{lcc c lcc}
\tablecaption{Best-fit coefficients of the pulsar continuum models for all 19
observing epochs
\label{tab:Tpsr_ab}}
\tabletypesize{\small}
\tablewidth{0pt}
\tablehead{
\colhead{Epoch} &
\multicolumn{2}{c}{1667 MHz} &&
\colhead{} &
\multicolumn{2}{c}{1665 MHz} \\
\cline{2-3} \cline{6-7}
\colhead{$i$} &
\colhead{$a^{(i)}$} &
\colhead{$b^{(i)}$} &&
\colhead{} &
\colhead{$a^{(i)}$} &
\colhead{$b^{(i)}$}\\
\colhead{}
& \colhead{(K)}
& \colhead{($10^{-4}\,\mathrm{K}\,(\mathrm{km\,s^{-1}})^{-1}$)}&&
& \colhead{(K)}
& \colhead{($10^{-4}\,\mathrm{K}\,(\mathrm{km\,s^{-1}})^{-1}$)}
}
\startdata
1	&	6.7	&	$	1.9	$	&&	&	6.7	&	$	-1.7	$	\\
2	&	6.6	&	$	3.9	$	&&	&	6.6	&	$	-2.3	$	\\
3	&	6.5	&	$	1.3	$	&&	&	6.4	&	$	-6.4	$	\\
4	&	6.5	&	$	2.2	$	&&	&	6.5	&	$	-2.1	$	\\
5	&	6.2	&	$	0.2	$	&&	&	6.2	&	$	-3.0	$	\\
6	&	6.5	&	$	1.2	$	&&	&	6.5	&	$	-5.2	$	\\
7	&	6.5	&	$	-0.04	$	&&	&	6.5	&	$	-6.0	$	\\
8	&	6.4	&	$	-0.7	$	&&	&	6.3	&	$	-7.8	$	\\
9	&	6.4	&	$	2.6	$	&&	&	6.3	&	$	-7.3	$	\\
10	&	6.3	&	$	1.9	$	&&	&	6.3	&	$	-1.6	$	\\
11	&	6.4	&	$	5.1	$	&&	&	6.3	&	$	-5.6	$	\\
12	&	6.5	&	$	-1.2	$	&&	&	6.4	&	$	-1.7	$	\\
13	&	6.5	&	$	4.9	$	&&	&	6.4	&	$	-2.7	$	\\
14	&	6.4	&	$	4.5	$	&&	&	6.3	&	$	-5.8	$	\\
15	&	6.5	&	$	2.2	$	&&	&	6.4	&	$	-7.8	$	\\
16	&	6.5	&	$	1.7	$	&&	&	6.5	&	$	-6.2	$	\\
17	&	6.5	&	$	6.9	$	&&	&	6.4	&	$	-7.2	$	\\
18	&	6.4	&	$	0.3	$	&&	&	6.3	&	$	-8.4	$	\\
19	&	6.4	&	$	4.4	$	&&	&	6.4	&	$	-4.0	$	
\enddata
\end{deluxetable*}

\section{Baseline Removal Results Comparison}
\label{sec:blrm_comp}

\begin{figure*}
\centering
\includegraphics[width=0.45\linewidth]{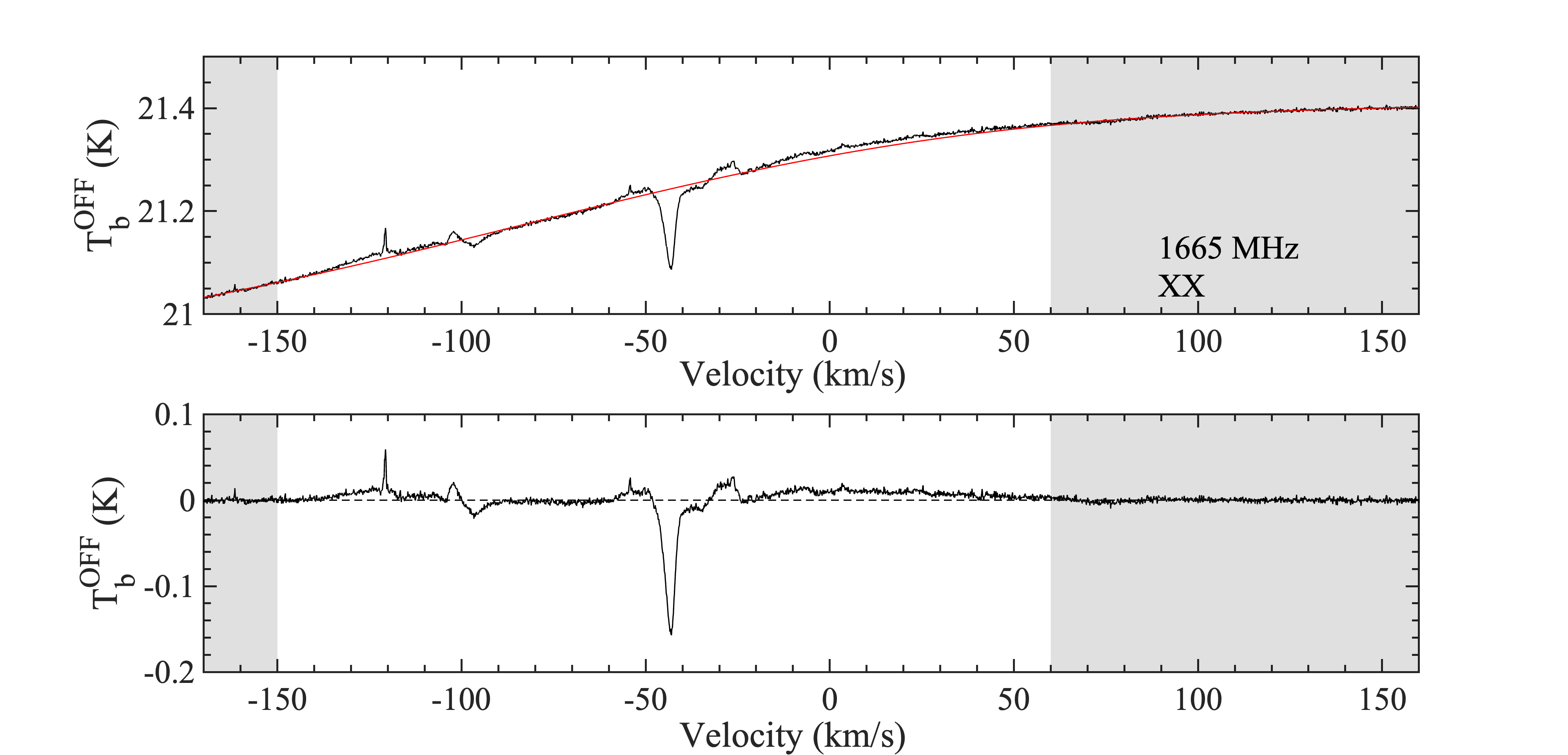}
\includegraphics[width=0.45\linewidth]{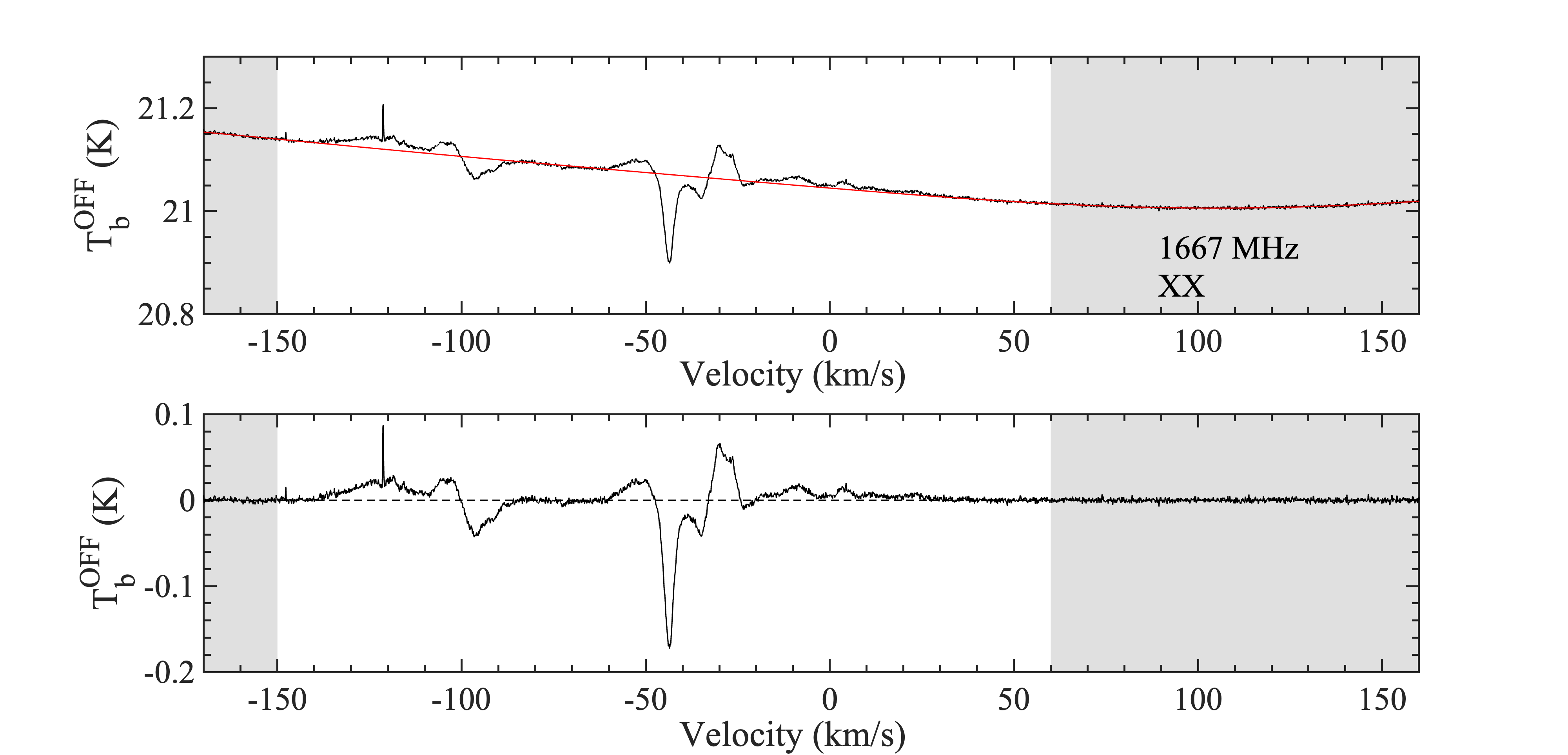}
\includegraphics[width=0.45\linewidth]{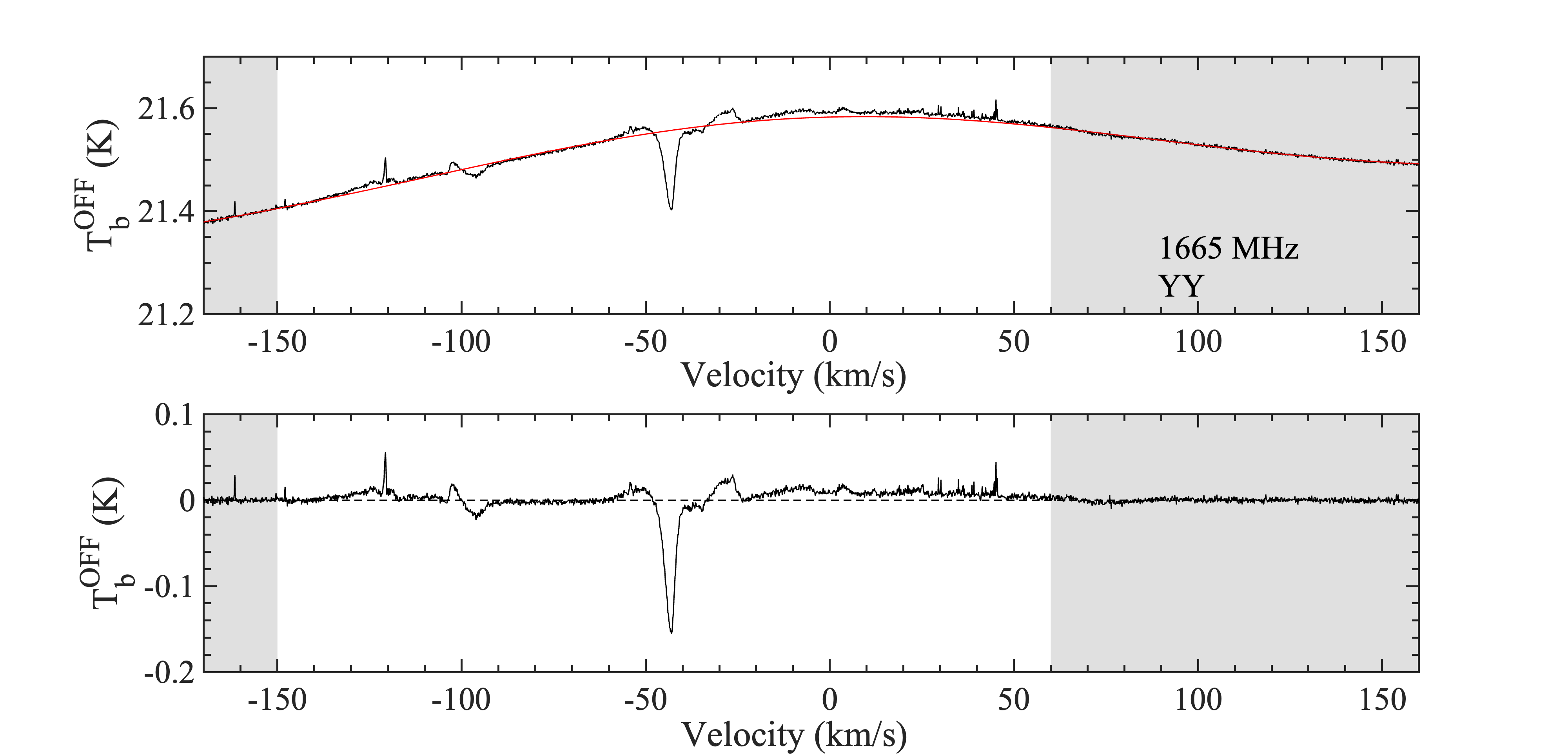}
\includegraphics[width=0.45\linewidth]{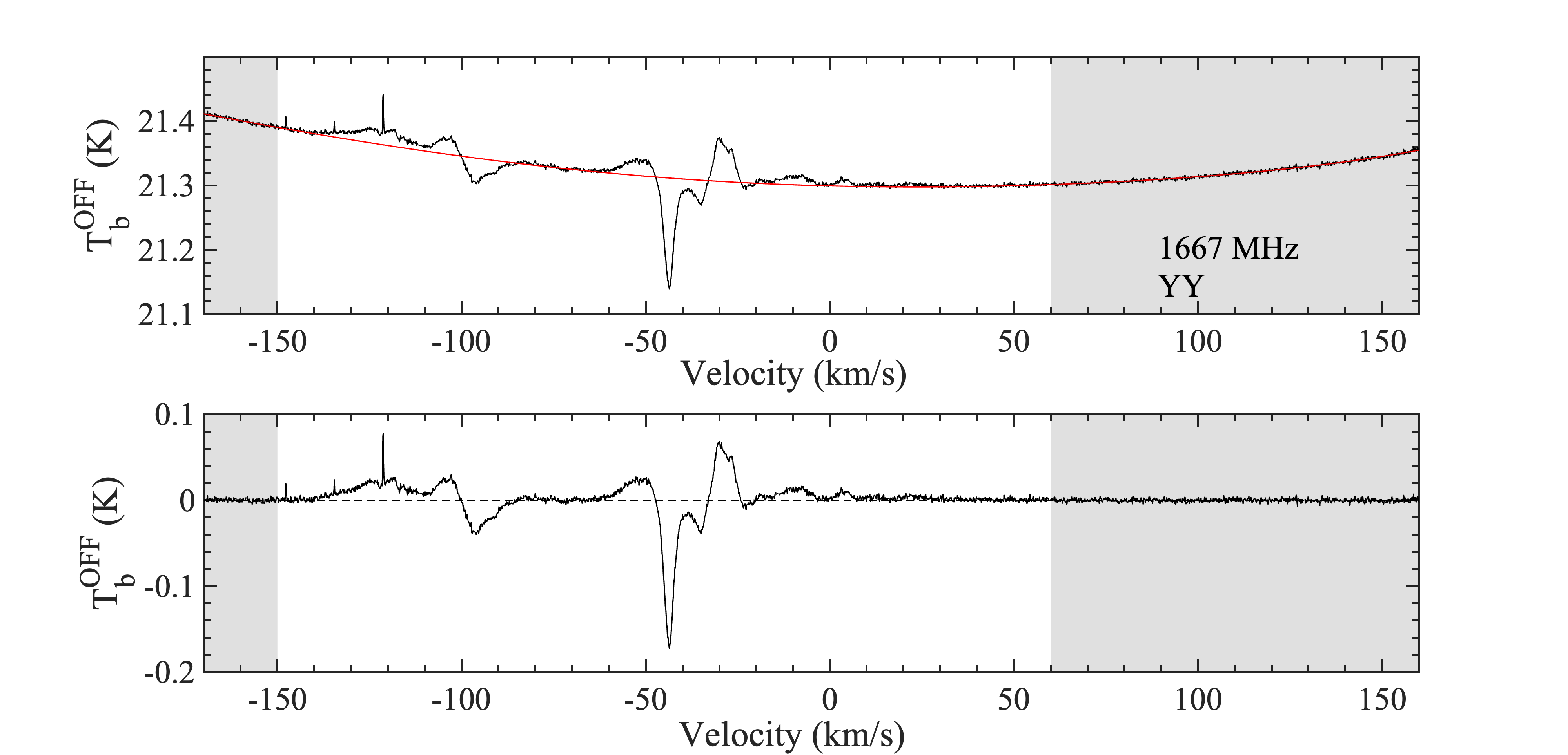}
\caption{Baseline fitting and subtraction for the pulsar-off OH main-line spectra.
\textit{Top left two panels:} 1665 MHz transition in XX polarization. The upper panel shows the raw pulsar-off spectrum (black) and the adopted baseline model (red), while the lower panel presents the baseline-subtracted spectrum (black). 
\textit{Bottom left two panels:} same as the top left panels, but for YY polarization. 
\textit{Top right panels:} same as the top left panels, but for the 1667 MHz transition in XX polarization. 
\textit{Bottom right panels:} same as the bottom left panels, but for the 1667 MHz transition in YY polarization. 
Gray shaded regions indicate the velocity intervals used for baseline fitting. 
} 
\vspace{0.2cm}
\label{fig:psroff_blrm_comp_mainline} 
\end{figure*}

\begin{figure}
\centering
\includegraphics[width=0.45\linewidth]{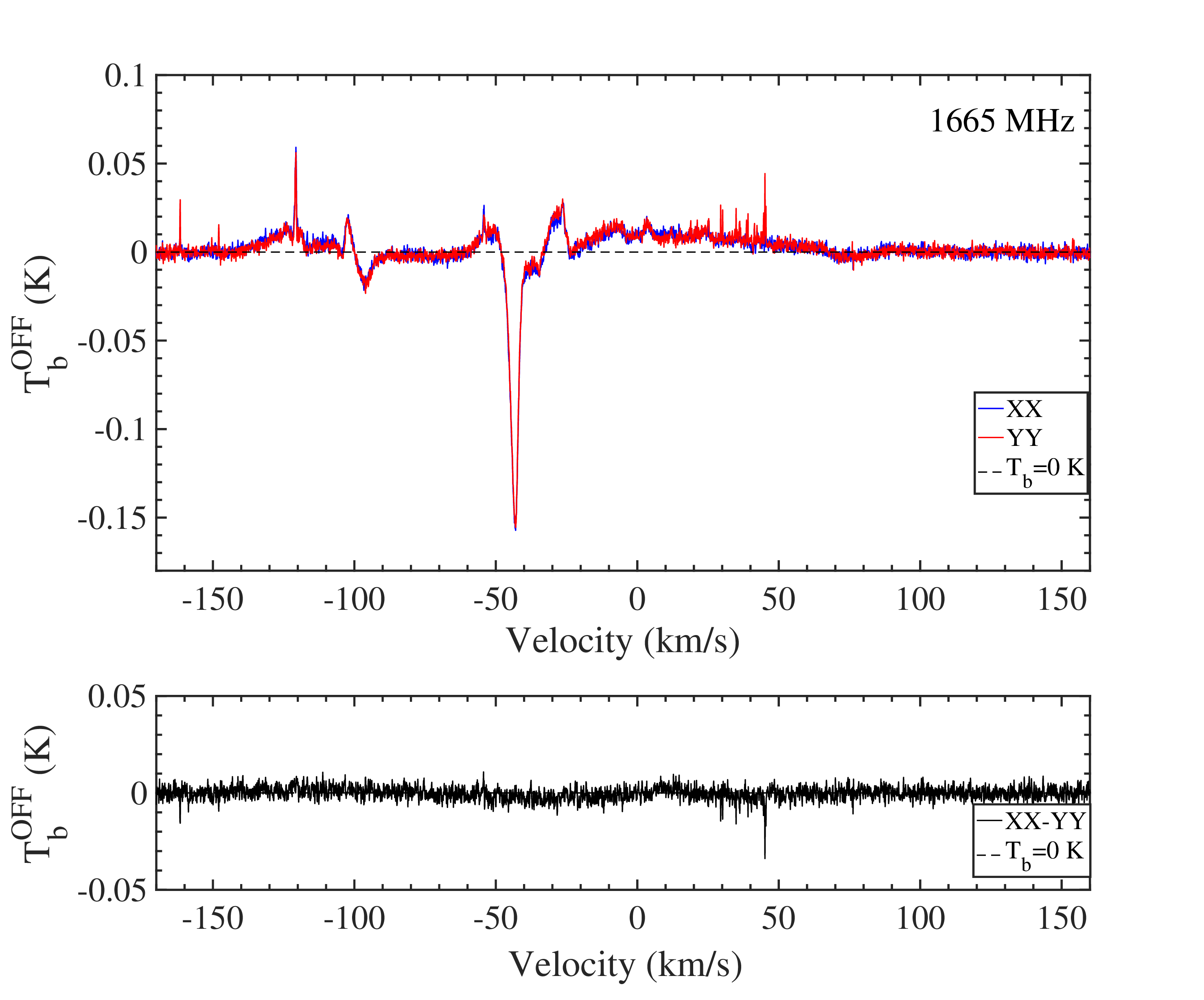}
\includegraphics[width=0.45\linewidth]{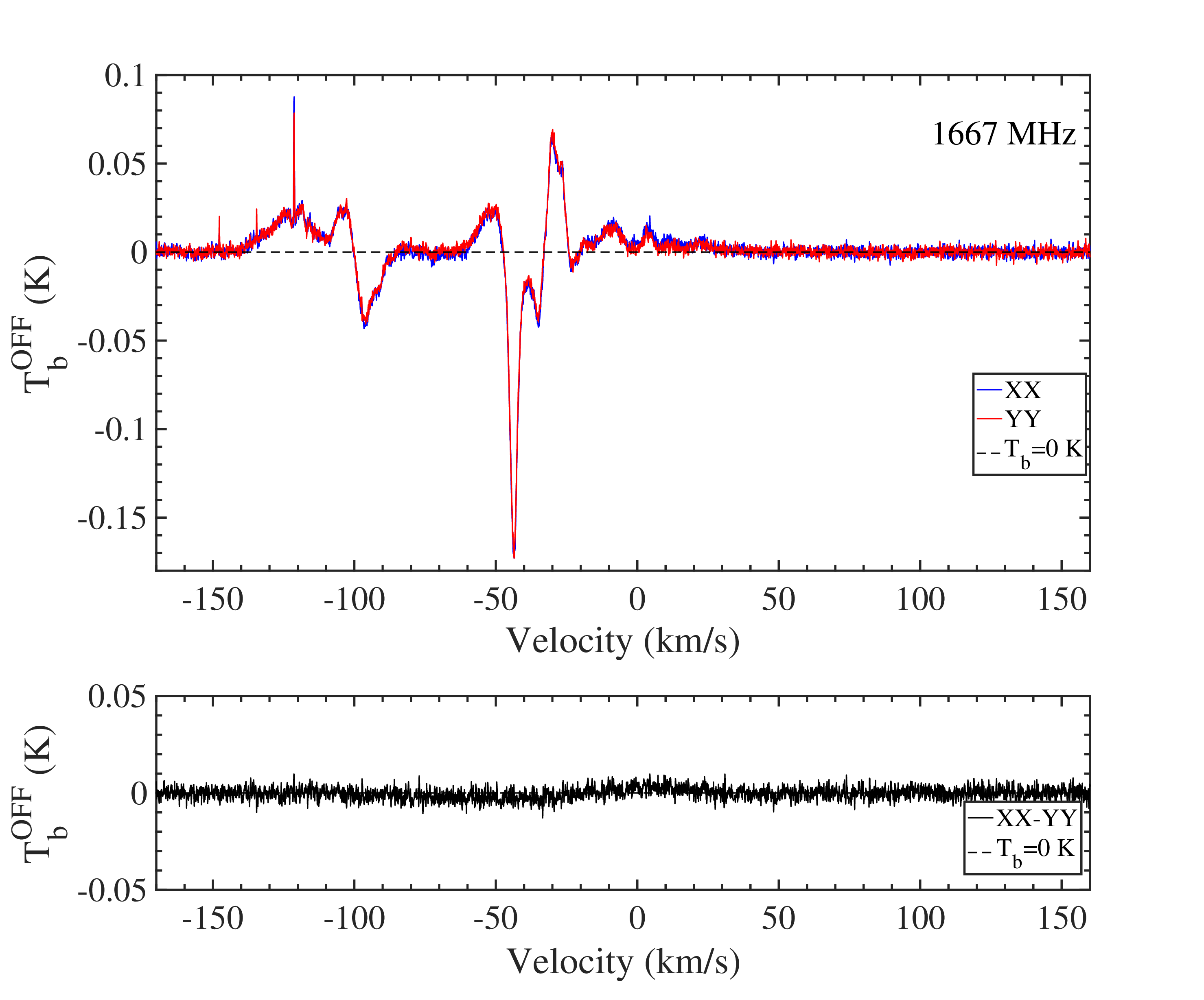}
\caption{Baseline-subtracted pulsar-off spectra in the XX (red) and YY (blue) polarizations for the 1665 MHz (left) and 1667 MHz (right) transitions. 
The top panels show the individual polarization spectra after baseline removal, while the bottom panels present the corresponding residual spectra (XX$-$YY).
} 
\vspace{0.2cm}
\label{fig:psroff_blrm_del} 
\end{figure}

For the pulsar-off OH main-line spectra, the adopted baseline solutions for both the 1665 and 1667 MHz transitions (XX and YY) are Fourier-series fits with three harmonics \citep[e.g.,][]{2001MNRAS.322..486B,2007MNRAS.382..594H,2008A&A...479..903P,2016A&A...585A.158H,2016A&A...591A..95F}. 
This choice satisfies the selection criteria described in Section \ref{sec:baseline_off} and yields consistent baseline-subtracted XX and YY spectra. 
Figure~\ref{fig:psroff_blrm_comp_mainline} illustrates the raw pulsar-off spectrum, the fitted baseline, and the baseline-subtracted spectrum for each transition and polarization. 
The baseline-fitting windows are indicated by the gray shaded regions, lying outside the line window ([$-150$,$60$] \kms). 
The velocity intervals used for the baseline fits are $[-171,-150]$ and $[60,230]$ \kms\ for the 1665 MHz XX polarization,
$[-380,-150]$ and $[60,250]$ \kms\ for 1667 MHz XX, 
$[-208,-150]$ and $[60,160]$ \kms\ for 1665 MHz YY,  
$[-208,-150]$ and $[60,160]$ \kms\ for 1667 MHz YY. 
Figure~\ref{fig:psroff_blrm_del} shows the baseline-subtracted pulsar-off spectra for the OH main lines in the XX and YY polarizations, together with their differences.

\section{Comparison of Gaussian Decompositions}
\label{sec:BIC_Gaussfit}
\begin{figure*}
\centering
\includegraphics[width=0.49\linewidth]{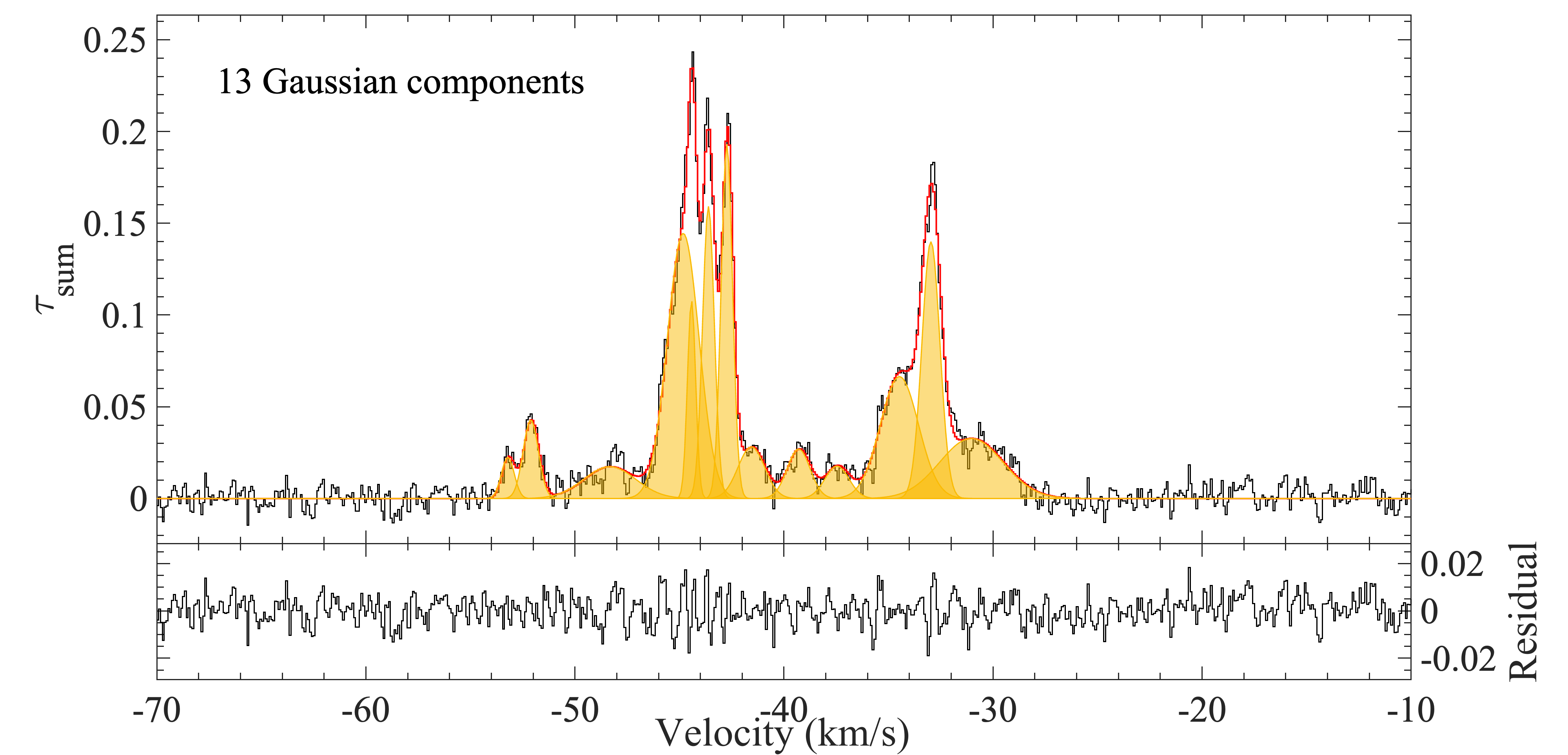}
\includegraphics[width=0.49\linewidth]{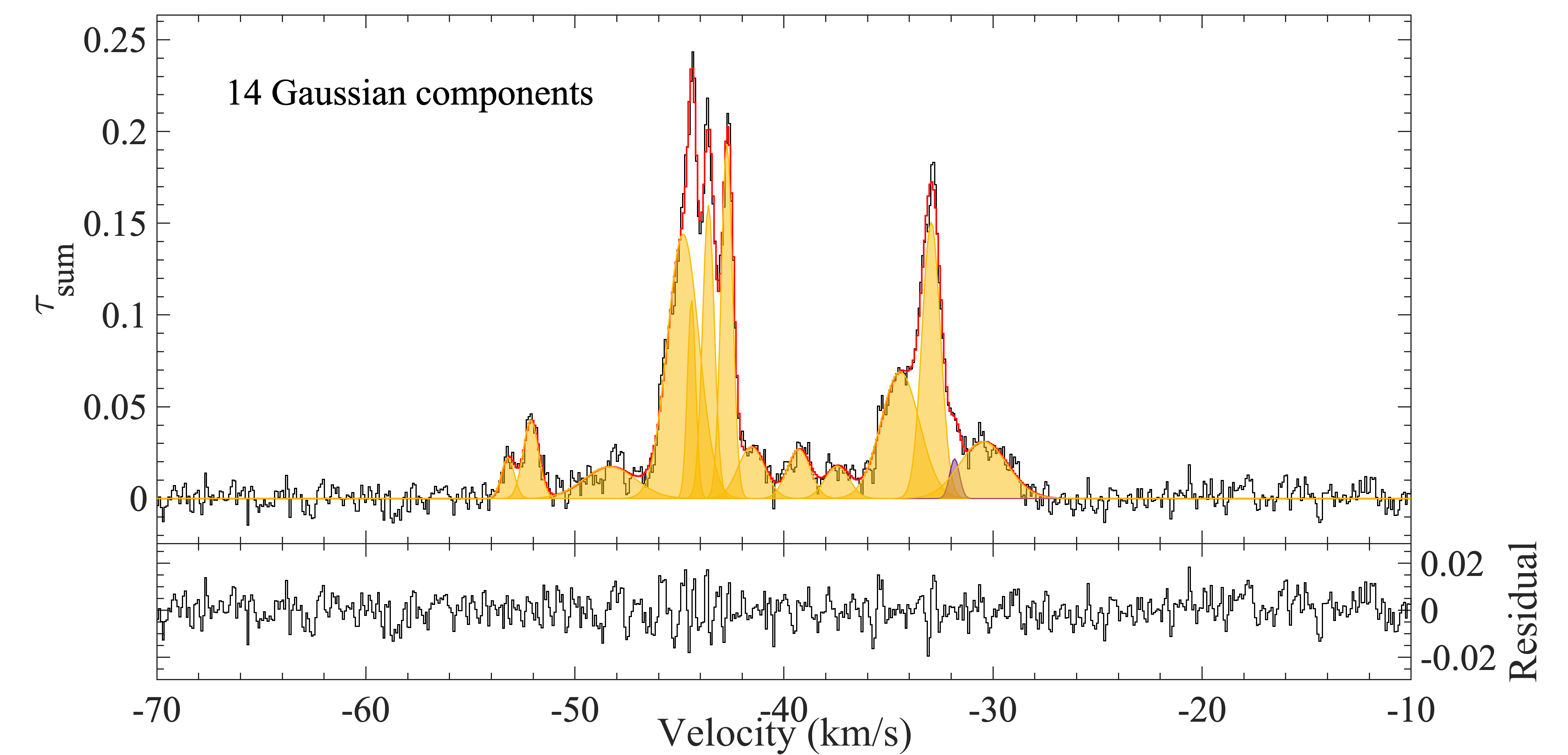}
\includegraphics[width=0.49\linewidth]{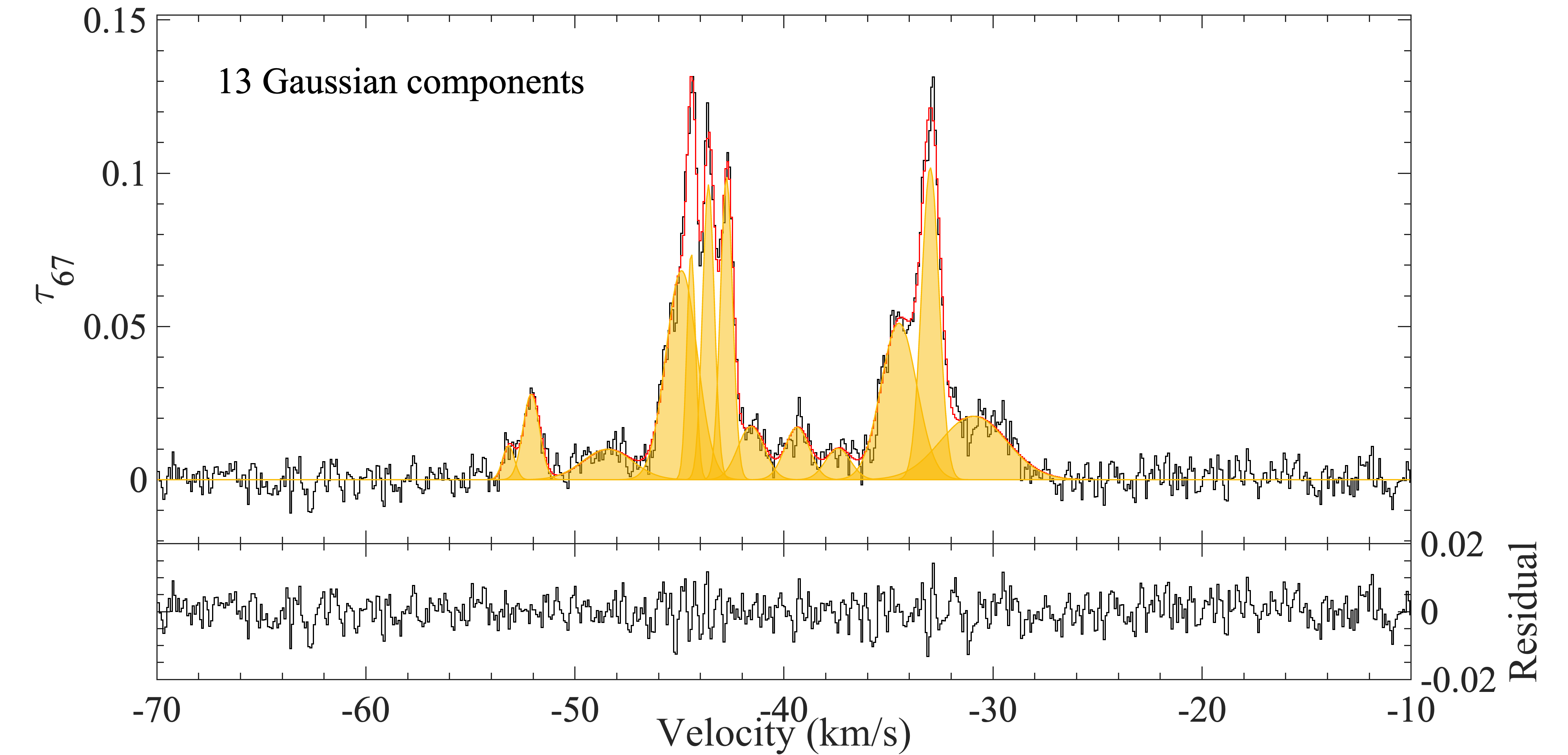}
\includegraphics[width=0.49\linewidth]{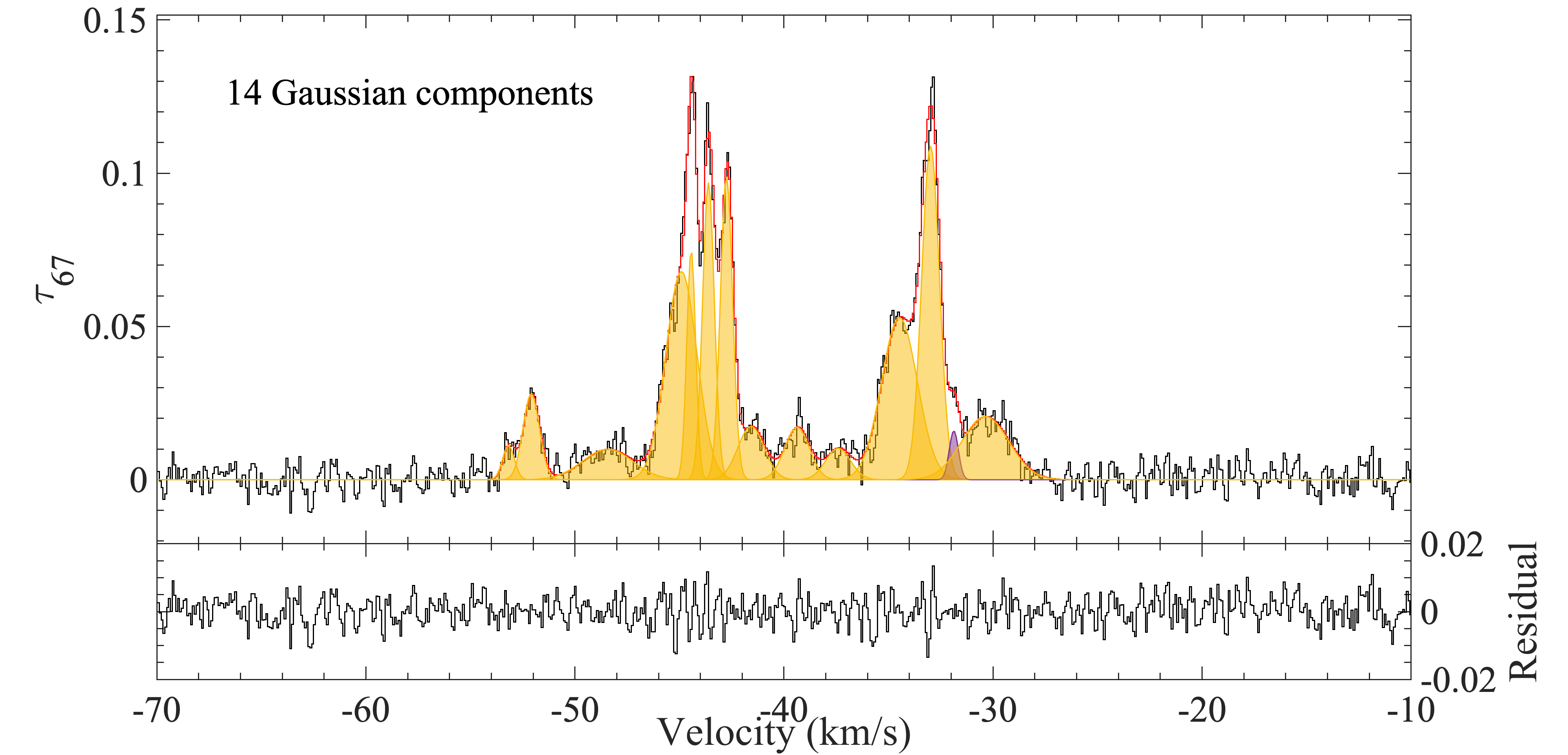}
\includegraphics[width=0.49\linewidth]{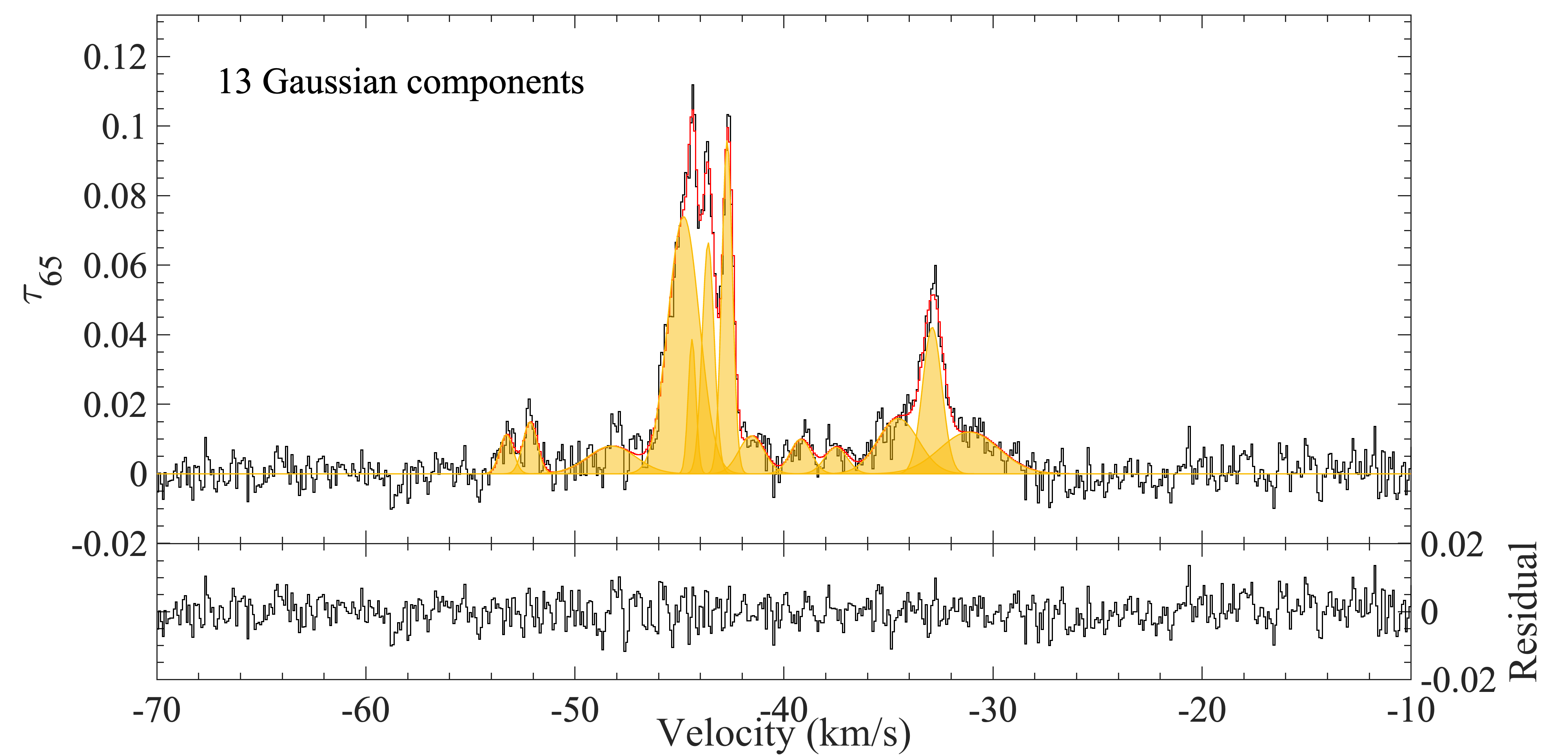}
\includegraphics[width=0.49\linewidth]{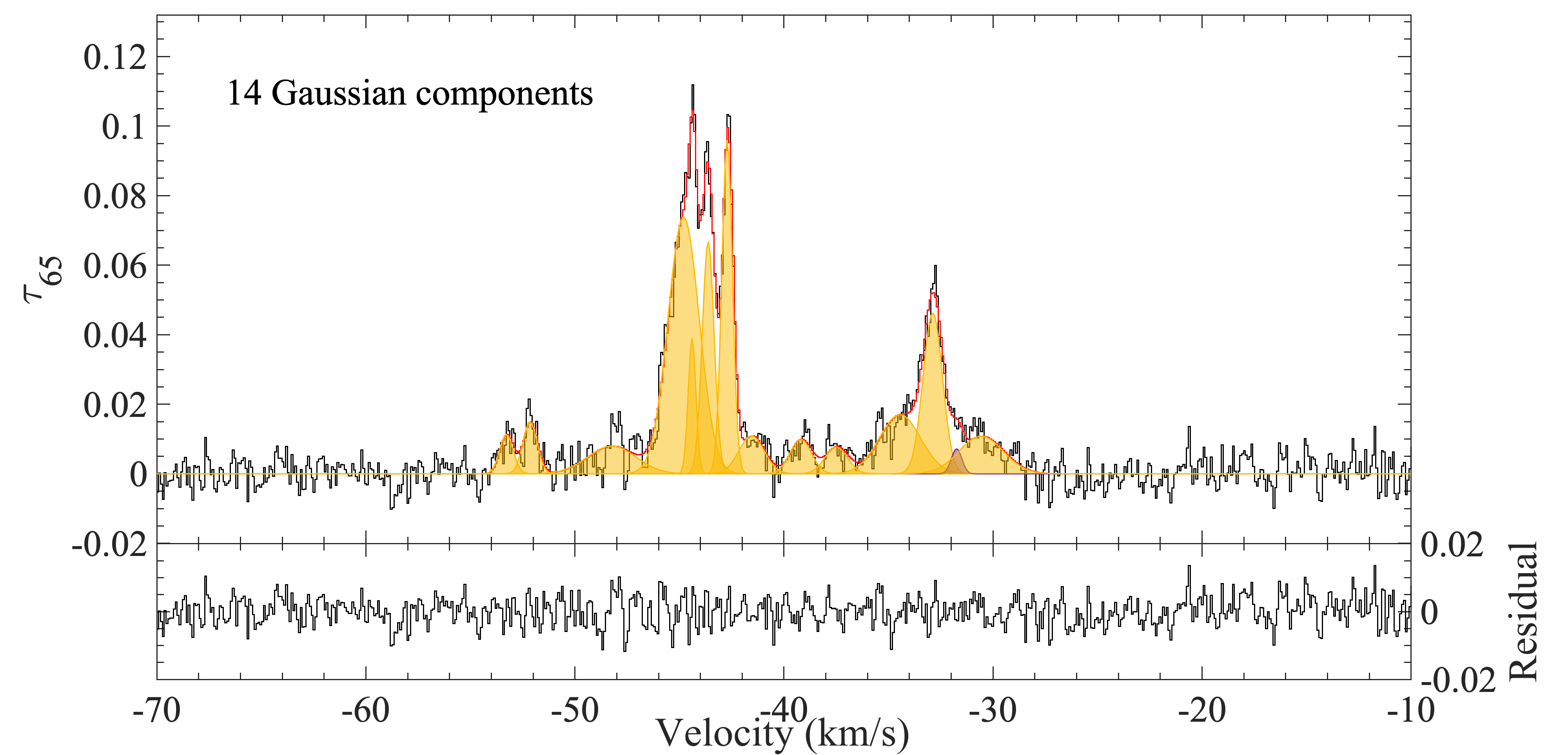}
\caption{Comparison of the Gaussian decompositions for $\tau_{\rm sum}$, $\tau_{\rm 67}$, and $\tau_{\rm 65}$ using 13 components (left panels) and 14 components (right panels). 
In each panel, the black and red solid lines represent the observed optical-depth profiles and fitted optical-depth profiles, respectively. 
The individual Gaussian components are shown as filled curves, with the additional 
component in the 14-component decomposition highlighted in purple.
} 
\vspace{0.2cm}
\label{fig:BIC_comp} 
\end{figure*}

Figure~\ref{fig:BIC_comp} compares the Gaussian decompositions of $\tau_{\rm sum}$, $\tau_{\rm 67}$, and $\tau_{\rm 65}$ using 13 and 14 components. 
The corresponding 
RSS and BIC values 
for each fit are summarized in Table~\ref{tab:BIC_comparison}.

\begin{deluxetable*}{lccc c lccc}
\tablecaption{Comparison of the RSS and BIC for 13- and 14-component Gaussian decompositions
\label{tab:BIC_comparison}}
\tablehead{
\colhead{} &
\multicolumn{3}{c}{13 Components} &&
\colhead{} &
\multicolumn{3}{c}{14 Components} \\
\cline{2-4} \cline{7-9}
\colhead{} &
\colhead{$\tau_{\rm sum}$} &
\colhead{$\tau_{\rm 67}$} &
\colhead{$\tau_{\rm 65}$} &&
\colhead{} &
\colhead{$\tau_{\rm sum}$} &
\colhead{$\tau_{\rm 67}$} &
\colhead{$\tau_{\rm 65}$}
}
\startdata
RSS &
0.02 & 0.01 & 0.01 &&
 &
0.02 & 0.01 & 0.01 \\
BIC &
$-6724.4$ & $-7212.0$ & $-7240.1$ &&
&
$-6724.9$ & $-7224.3$ & $-7219.2$
\enddata
\end{deluxetable*}

\section{Comparison of Smoothed OH Main-line Spectra with \hi\ and $^{12}$CO Emission}
\begin{figure*}
\centering
\includegraphics[width=0.8\linewidth]{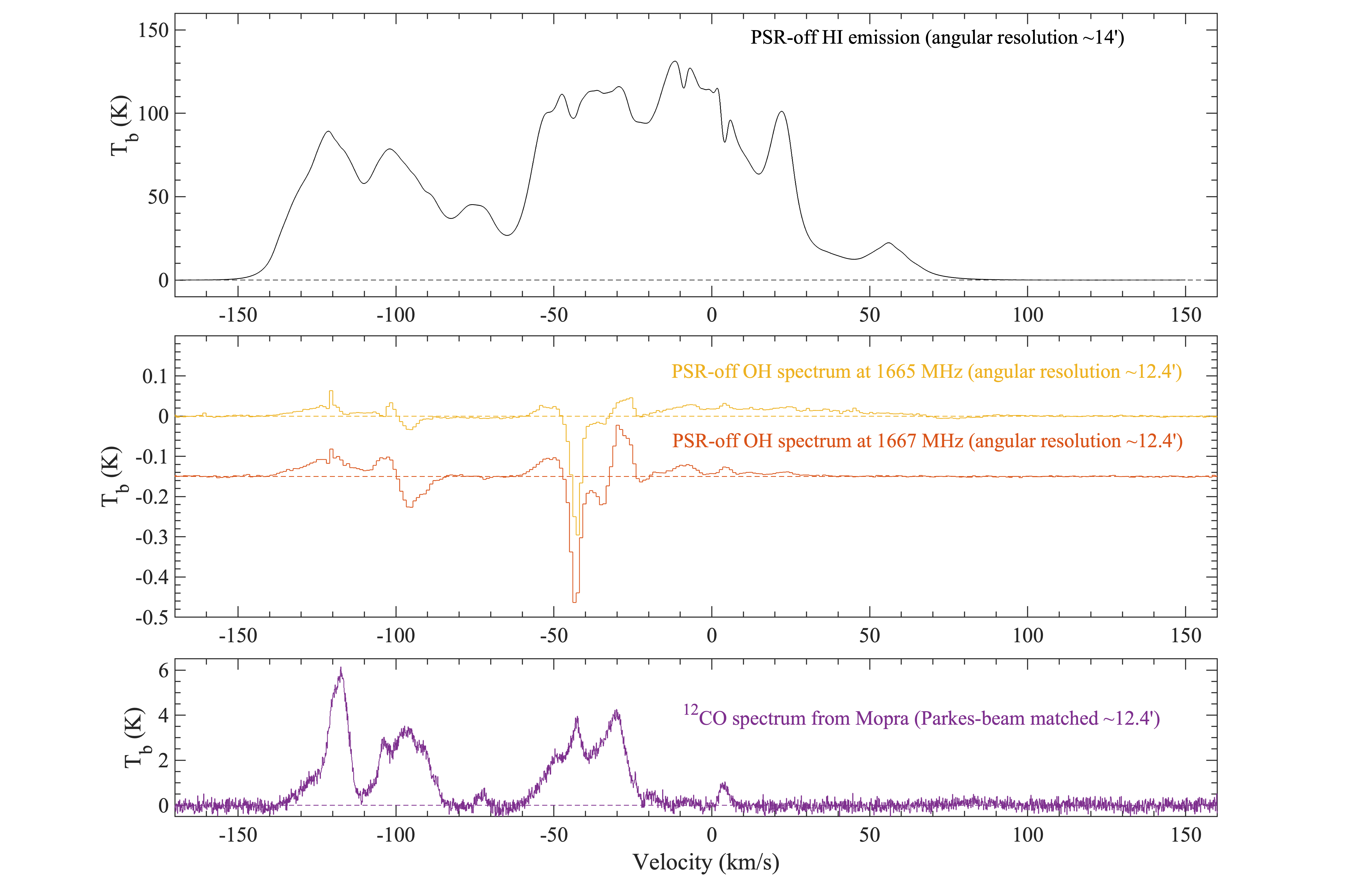}
\caption{Top: same as Figure~\ref{fig:blrm_tau_blrm_psroff}.
Middle: pulsar-off OH main-line spectra at 1665 MHz (yellow) and 1667 MHz (red) towards PSR~J1644$-$4559 observed with the Parkes UWL and smoothed to a velocity resolution of $\sim1.1$ \kms. 
Bottom: Same as Figure~\ref{fig:blrm_tau_blrm_psroff}.}
\vspace{0.2cm}
\label{fig:OH_smooth} 
\end{figure*}

Figure~\ref{fig:OH_smooth} compares the two OH main-line spectra, smoothed to a velocity resolution of $\sim1.1$ \kms, with the \hi\ emission and $^{12}$CO emission spectra.
\label{sec:OH_smooth}

\section{Baseline Ripple Removal of the Beam-convolved $^{12}\mathrm{CO}$ Spectrum}
\label{sec:CO_blrm}
\begin{figure*}
\centering
\includegraphics[width=0.8\linewidth]{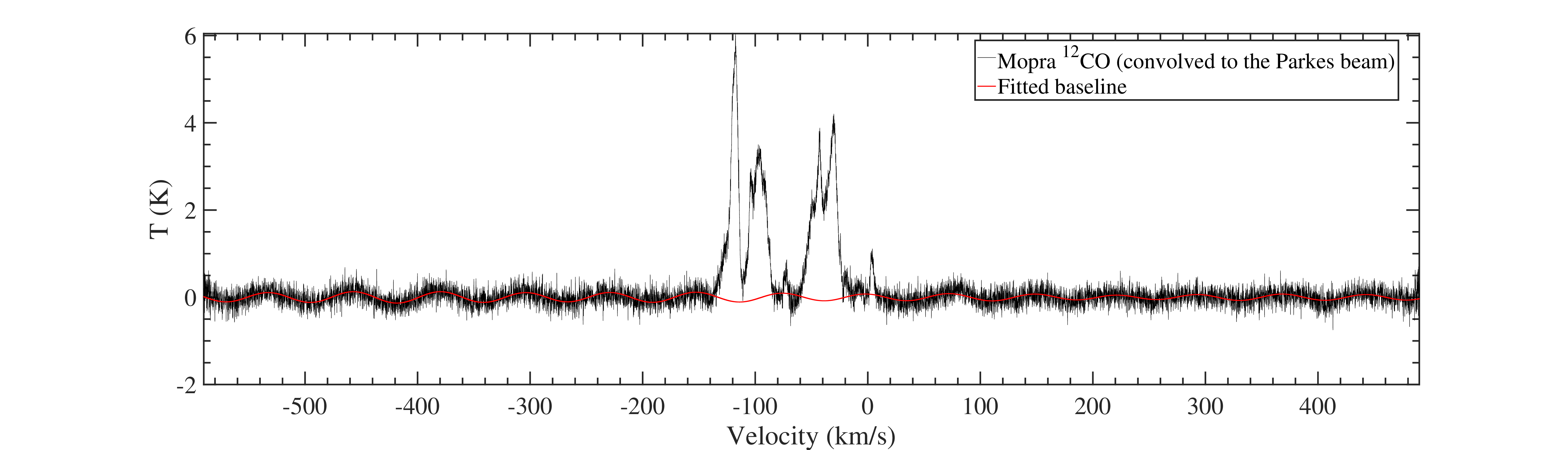}
\includegraphics[width=0.8\linewidth]{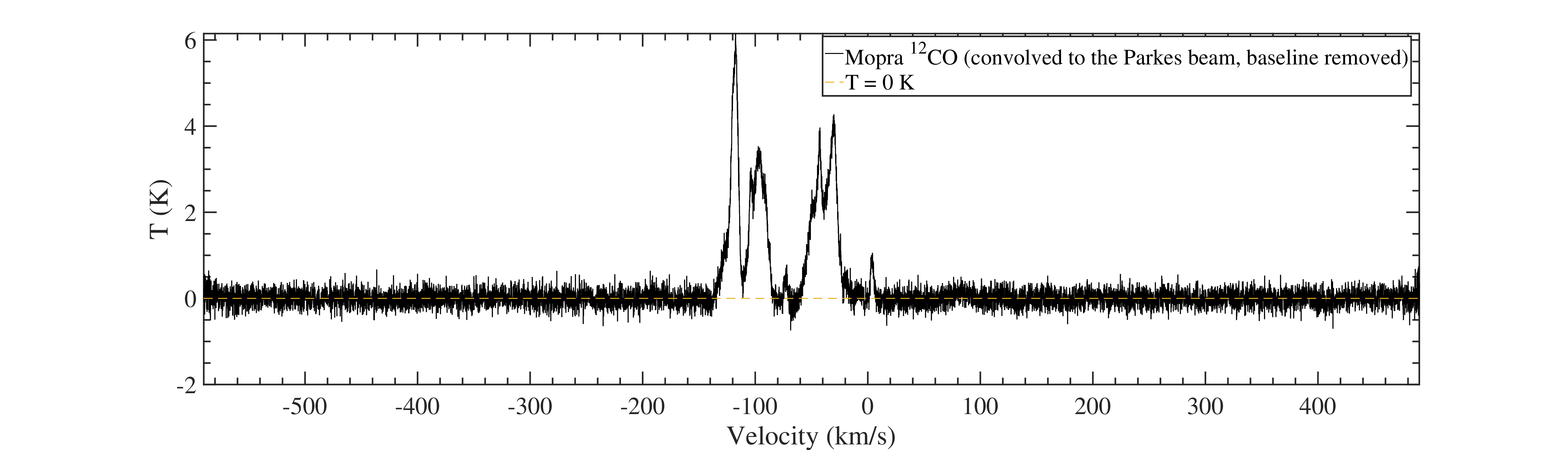}
\caption{Top panel: Mopra $^{12}\mathrm{CO}$ spectrum convolved to the Parkes beam (black curve) with the fitted sinusoidal baseline model overlaid in red. Bottom: cleaned, baseline-subtracted $^{12}\mathrm{CO}$ spectrum. The horizontal yellow dashed line marks $T = 0$ K.}
\vspace{0.2cm}
\label{fig:CO_blrm} 
\end{figure*}

The beam-convolved Mopra $^{12}$CO spectrum exhibits periodic baseline ripples (black curve, top panel of Figure~\ref{fig:CO_blrm}. To remove these artifacts, we modeled the ripple structure across the line-free velocity intervals [$-590$, $-150$] \kms\ and [50, 490] \kms\ using a three-component sinusoidal function.
The best-fitting baseline is parameterized as $T_{\rm BL}(v)$ = 0.01sin(0.06$v$-1.91) + 0.03sin(0.08$v$+0.13) + 0.09sin(0.08$v$+2.04), 
where $T_{\rm BL}$ is the baseline brightness temperature, and $v$ is the velocity. The fitted baseline model is shown in red in the top panel of Figure~\ref{fig:CO_blrm}.
Subtracting this model from the convolved spectrum generates the cleaned, baseline-corrected spectrum shown in the bottom panel of Figure~\ref{fig:CO_blrm}.


\bibliography{sample701}{}
\bibliographystyle{aasjournalv7}



\end{document}